\documentclass[11pt]{article}
\pdfoutput = 1

\usepackage[utf8]{inputenc}
\usepackage{color,graphicx}
\usepackage{amsmath}
\usepackage{verbatim}
\usepackage{amssymb}
\usepackage{physics}
\usepackage{amsfonts}
\usepackage{cite}
\usepackage{array}
\usepackage{setspace}
\usepackage{float}
\usepackage{url}
\usepackage{tikz}
\usepackage{graphicx}
\usepackage{fancybox}
\usepackage{tensor}
\usepackage{tikz}
\usepackage{cite}
\usepackage{caption}
\usepackage{subcaption}
\allowdisplaybreaks

\usepackage[margin = 2.2cm]{geometry}
\usepackage[ragged]{footmisc}
\usepackage{hyperref}
\hypersetup{
    colorlinks,
    citecolor=blue,
    filecolor=black,
    linkcolor=blue,
    urlcolor=blue,
    linktocpage=true
}

\def\nn{\nonumber}

\def\l{\lambda}

\def\g{\gamma}

\def\Tr{\operatorname{Tr}}

\newcommand{\be}{\begin{equation}}
\newcommand{\ee}{\end{equation}}
\newcommand{\bea}{\begin{align}}
\newcommand{\eea}{\end{align}}
\newcommand{\bi}{\begin{itemize}}
\newcommand{\ei}{\end{itemize}}
\newcommand{\bg}{\begin{gather}}
\newcommand{\eg}{\end{gather}}

\def\bg{\begin{gather}}
\def\eg{\end{gather}}

\newcommand{\jt}{{\text{JT}}}
\newcommand{\lr}[1]{\left( #1 \right)}
\newcommand{\lrb}[1]{\left[ #1 \right]}

\def\t{\text}
\def\rb{\rangle}
\def\lb{\langle}

\def\pb{p}

\def\a{\alpha}

\def\nn{\nonumber}
\def\rb{\rangle}
\def\lb{\langle}
\def\ol{\overline}

\def\t{\text}
\def\ol{\overline}

\def\bmax{{b_{\t{max}}}}

\def\hbu{\mathcal{H}_{\t{BU}}}

\def\qq{\qquad}
\def\q{\quad}

\numberwithin{equation}{section}

\begin{document}

\thispagestyle{empty}

\begin{center}
\vspace*{.4cm}
{\LARGE\bfseries Operators for Closed Universes from $\alpha$-States
\par}
\vspace{0.4in}
{\bfseries Xi Dong\textsuperscript{1}, Mykhaylo Usatyuk\textsuperscript{2,3}\par}
\vspace{0.25in}
{\small
\textsuperscript{1}Department of Physics, University of California, Santa Barbara, CA 93106, USA\\[3pt]
\textsuperscript{2}Kavli Institute for Theoretical Physics, University of California, Santa Barbara, CA 93106, USA\\[3pt]
\textsuperscript{3}School of Natural Sciences, Institute for Advanced Study, Princeton, NJ 08540, USA\par}
\vspace{0.18in}
{\small\ttfamily xidong@ucsb.edu\qquad musatyuk@ias.edu\par}
\end{center}

\vspace{0.4in}
\begin{abstract}
In this paper we propose a construction of quantum states and operators for AdS$_2$ big bang/big crunch closed universes in Jackiw--Teitelboim gravity. The construction uses the $\alpha$-states of a nonperturbative completion of the theory, and the natural operators associated with canonical observables have off-diagonal matrix elements between $\alpha$-sectors. This off-diagonal structure allows the operators to be non-commuting, and we explain how these operators are evaluated using new rules for the Euclidean gravitational path integral. We show perturbatively that our construction reproduces canonical gravity for a large subspace of states. We also discuss two quantizations of an observable that diverges classically at the big bang/big crunch singularities.

\end{abstract}

\pagebreak
\setcounter{page}{1}
\tableofcontents
\newpage


\section{Introduction}
In this work we will be interested in defining non-perturbative observables in quantum gravity (QG) in a closed universe. Classically, these are spacetimes of the form $M=\Sigma \times \mathbb{R}$ where $\Sigma$ is a closed spatial manifold without boundary. Let us first review how observables are defined at the classical level. In classical GR an observable is any diffeomorphism invariant function on the set of solutions. The simplest observables are diffeomorphism invariant integrals over the entire spacetime
\be \label{eqn:gauge_inv_op}
\int_M d^{d}x \sqrt{-g} A(x)\,,
\ee
where $A(x)$ is any scalar quantity. For example, we can take it to be the Kretschmann scalar $A(x)=R_{\mu \nu \rho \sigma}R^{\mu \nu \rho \sigma}(x)$. This is highly non-local and informs us about very coarse grained features of the spacetime, and one would like to define more local observables. This problem was solved long ago \cite{Geheniau:1956invariants,Geheniau:1956quatorze,Komar:1958ymq,Bergmann:1960wb,DeWitt:1962cg} by noting that one can dress to a gauge invariant feature of the spacetime. As an example \cite{DeWitt:1962cg,Marolf:1994wh},
\be \label{eqn:dewitt_deltafn}
\int_M d^d x\,\delta^{(d)}\lr{C_a(x)-c_a^{0}} \left| \det \partial_\mu C_a \right| A(x) = \sum_{\substack{x_i\\C_a(x_i)=c_a^0}} A(x_i)
\ee
measures the sum of the values of $A(x)$ at the points where $C_a(x)=c_a^0$.\footnote{Our conventions are $\int d^d x\,\delta^{(d)}(x)f(x)=f(0)$ and with $a=1,\ldots,d$ we have that $\delta^{(d)}(C_a(x))= \sum_{C_a(x_i)=0}\frac{\delta^{(d)}(x-x_i)}{|\det \partial_\mu C_a (x_i)|}$. The quantity $|\det \partial_\mu C_a (x)|$ is a density of weight $1$, it is included inside the observable to make the integral diff invariant.} The scalars $C_{a}$ used as a system of clocks and rods are chosen from any dynamical scalar quantity such as fields $\phi_i$, field strength invariants $F_{\mu \nu} F^{\mu \nu}$, or curvature invariants. At the classical level these observables allow us to reconstruct the properties of a solution.

As a first attempt at constructing a quantum theory, one can carry out the canonical quantization procedure and assign to each  classical observable an operator $\mathcal{O}$. Given a quantum state $|\psi\rb$ one can probe its properties by evaluating expectation values $\lb \psi | \mathcal{O} | \psi \rb$, see \cite{Marolf:1994wh,Marolf:1994ss,Marolf:1994nz,Brown:1994py,Rovelli:1990ph,Giddings:2005id,Gary:2006mw,Giddings:2007nu,Marolf:2009wp,Giddings:2006vu} for some examples.\footnote{To extract gauge invariant information about the state $|\psi\rb$, one does not need to evaluate expectation values between different closed universe states $|\psi\rb,|\phi\rb$ such as $\lb \phi | \mathcal{O} |\psi \rb$. After all, an observer living in a single closed universe only ever experiences their state $|\psi\rb$.} By evaluating a large set of such expectation values the details of the state can be reconstructed. We would like to find a realization of these operators in a more complete theory than canonical quantization which is what we will do in this work for AdS$_2$ cosmologies in Jackiw--Teitelboim (JT) gravity.

\paragraph{The Hilbert space of closed universes and $\alpha$-states.} Suppose one is given any UV complete bulk QG theory which assigns an amplitude $\zeta(J)\in\mathbb{C}$ to each allowed Euclidean boundary condition $J$ including disjoint unions $J=J_1\sqcup\cdots\sqcup J_n$. Assume boundary conditions commute $\zeta(J_1 \sqcup J_2)= \zeta(J_2 \sqcup J_1)$. Under some minimal assumptions explained in \cite{Marolf:2020xie,Colafranceschi:2023PathIntegrals} this structure defines a Hilbert space of closed-universes known as the baby-universe Hilbert space $\hbu$. The states are formal linear combinations of boundary conditions, and the inner product is defined through $\zeta$ by\footnote{Throughout we denote states in $\hbu$ with square brackets, this is standard notation to distinguish them from states in canonical quantization.}
\be
|\psi] =\sum_{i=1}^m a_i |J_{i,1}\sqcup \cdots \sqcup J_{i,n_i}] \in \hbu, \qq [\phi | \psi ] \equiv \zeta(\phi^\dag \sqcup \psi)\,,
\ee 
where we have introduced a choice of CPT conjugated boundary conditions $J^\dag$ with the remaining notation clear. Assuming the amplitudes satisfy reflection positivity $[\psi | \psi] \geq 0$ this structure defines a Hilbert space. We can introduce an operator $Z(J)$ which adds a boundary condition to the state $Z(J)|J_1 \sqcup \cdots \sqcup J_n] = |J \sqcup J_1 \sqcup \cdots \sqcup J_n]$. We denote the state with no boundaries as the Hartle-Hawking state $|\t{HH}]$. With these conventions, an arbitrary amplitude is an expectation value in this state
\be \label{eqn:intro_hh_amplitude}
\zeta(J_1\sqcup\cdots\sqcup J_n)=[\t{HH}|Z(J_1)\cdots Z(J_n)|\t{HH}]\,,
\ee
Since boundary conditions commute within $\zeta$ we have that these operators are normal $[Z(J)^\dag, Z(J)]=0$. They can therefore be simultaneously diagonalized in an eigenbasis $|\alpha]$ with $[\alpha|\alpha']=\delta(\alpha-\alpha')$. We can expand both the Hartle-Hawking state and the operators in this basis as
\be \label{eqn:HH_defn}
|\t{HH}]=\sqrt{\aleph}\int d\alpha\,\sqrt{p_\alpha}|\alpha],\qquad
Z(J)=\int d\alpha\,Z_\alpha(J)|\alpha][\alpha|\,.
\ee
Here $\aleph=\zeta(\emptyset)=[\t{HH}|\t{HH}]$ is the vacuum amplitude/sum over geometries without boundary. The probability density is $p_\alpha=|[\alpha|\t{HH}]|^2/\aleph$, with $\int d\alpha\,p_\alpha=1$, and $Z_\alpha(J)$ is the partition function in a fixed $\alpha$-sector. This immediately gives 
\begin{align}\label{eq:alphaavg}
\zeta(J_1\sqcup\cdots\sqcup J_n)=[\t{HH}|Z(J_1)\cdots Z(J_n)|\t{HH}]=\aleph\int d\alpha\,p_\alpha Z_\alpha(J_1)\cdots Z_\alpha(J_n)\,.
\end{align}
The amplitudes supplied by the QG theory have now been reinterpreted as: 1) quantum mechanical expectation values, 2) an integral over $\alpha$-parameters which form a basis for this Hilbert space. These are the $\alpha$-parameters originally considered by Coleman/Giddings/Strominger\cite{Coleman:1988cy,Giddings:1988cx}. There are a few important points:
\begin{itemize}
    \item It has been argued that in QG there is a one-dimensional closed universe Hilbert space per $\alpha$-sector \cite{Almheiri:2019hni,Penington:2019kki,Marolf:2020xie,McNamara:2020uza,Usatyuk:2024mzs,Usatyuk:2024isz}.
    
    \item The baby universe Hilbert space has no clear relation to the Hilbert space obtained from canonical quantization. It's thus not clear how to construct relational observables similar to \eqref{eqn:dewitt_deltafn} to extract information about the states $|\alpha] \in \mathcal{H}_{\t{BU}}$.
    \item The most natural gravity calculations involve adding boundaries $Z(J)$ which are diagonal in $\alpha$, but there are many abstract off-diagonal operators $|\alpha][\alpha'|$ that have no clear gravitational description. These operators need not commute, and hence should be crucial for reproducing standard non-commuting operators \eqref{eqn:dewitt_deltafn}.
\end{itemize}
\textbf{In this work} we address the latter two points in two-dimensional JT gravity, which admits big bang/big crunch closed universes and has a non-perturbative description in terms of $\alpha$-states \cite{Saad:2019lba}. We will be interested in the limit of large topological entropy $S_0$, in which each additional handle in the Euclidean gravitational path integral is suppressed by a factor of $e^{-2S_0}$. Our main goal is to embed the states and operators of canonically quantized gravity (CQG) into the baby-universe Hilbert space.

Our main result is a proposal for the map from a subspace of CQG states into the baby-universe Hilbert space, together with a corresponding mapping of observables
\be
V:\mathcal{H}_{\mathrm{code}}\subset\mathcal{H}_{\mathrm{CQG}}\longrightarrow\hbu,
\qquad |\psi\rangle\longmapsto|\psi]=V|\psi\rangle,
\qquad \mathcal{O}\longmapsto\hat{\mathcal{O}}.
\ee
\emph{We emphasize that we do not know of a fundamental principle which uniquely selects the map $V$.} We will take the obvious map given by taking the Euclidean data which specifies the CQG state and promoting it to a state in $\hbu$. This embedding preserves inner products up to exponentially small corrections in $S_0$ for the subspace of states in which the maximum spatial size $b$ of the closed universe is sufficiently small compared with $e^{S_0/3}$. This is a dynamical consequence of the theory. Furthermore, expectation values of operators agree with those of canonical gravity to exponential accuracy in $S_0$, in a sense to be made precise in section~\ref{sec:off-diagonal-expectationvals}.
Thus the predictions of canonically quantized gravity for our subset of states can be recovered within $\hbu$. In this sense, the agreement becomes exact in the limit $S_0 \to \infty$, which plays the role of the $G_N \to 0$ limit in our theory.

The key conceptual result of this work is that the natural operators which reproduce CQG have off-diagonal matrix elements in the $\alpha$ basis
\be
\hat{\mathcal{O}}
=\int d\alpha\,d\alpha'\,\mathcal{O}_{\alpha \alpha'}|\alpha][\alpha'|\,.
\ee
This off-diagonal structure allows them to be non-commuting, which is crucial for obtaining a non-trivial operator algebra as expected for any quantum theory.

The outline of the rest of the paper is as follows. In section \ref{sec:CQG} we discuss the classical phase space, gauge-invariant observables, and canonical quantization of Lorentzian closed universes in JT gravity. We construct gauge invariant operators that classically diverge at the big bang/big crunch singularities.

In section \ref{sec:alpha} we construct the map $V$ from this subspace of CQG states into $\hbu$. We discuss how large the universe can be while still admitting a semiclassical description. We represent gauge-invariant gravity operators by operators that are off-diagonal in the $\alpha$ basis and explain how we reproduce standard Lorentzian gravity in closed AdS$_2$ universes. Furthermore, we explain how to use the Euclidean gravitational path integral to calculate expectation values of off-diagonal operators. We examine the classical observables that diverge at big bang/big crunch in $\hbu$. We give two possible quantizations, one that can diverge and one that remains bounded. This highlights the ambiguities present in defining the operator at finite $S_0$.

In section \ref{sec:multiple_universes} we discuss how to extend our results to multiple disconnected copies.

\section{AdS$_2$ closed universes}
\label{sec:CQG}
\begin{figure}
    \centering
    \includegraphics[width=0.25\linewidth]{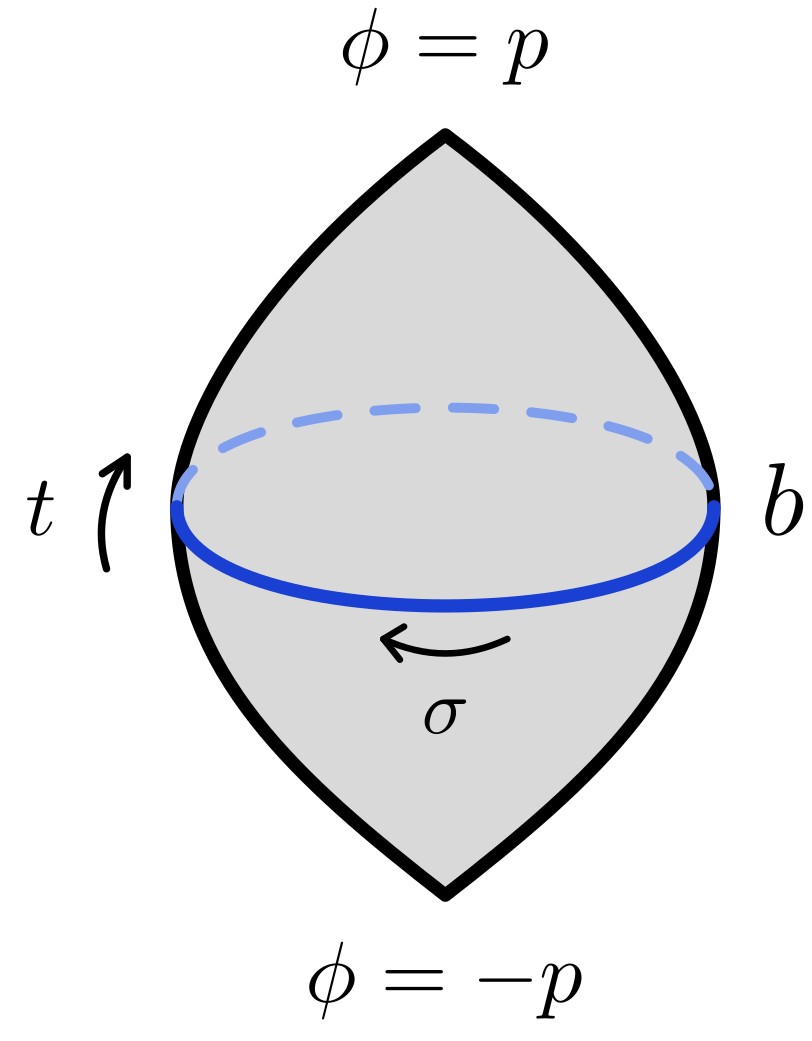}
    \qq \qq
    \includegraphics[width=0.25\linewidth]{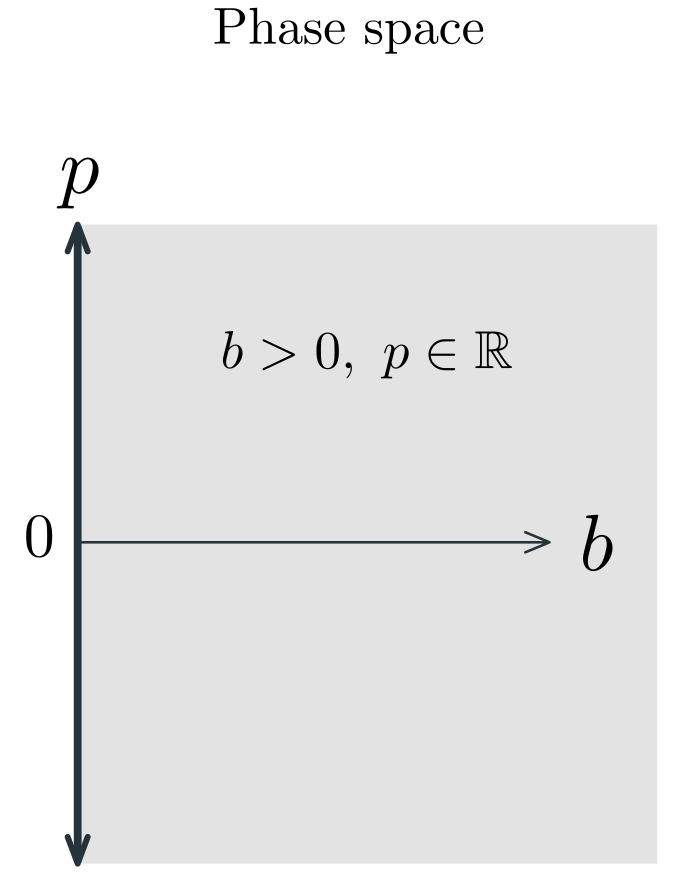}
    \caption{The big bang/big crunch closed universe solution in JT gravity (left). The dilaton takes minimal/maximal values at the big bang/big crunch. The classical phase space is parameterized by $(b,p)$ (right).}
    \label{fig:closeduniverse}
\end{figure}
The Lorentzian action, classical solutions, and symplectic form for JT gravity in a big bang/big crunch closed universe are \cite{Navarro-Salas:1992bwd,Usatyuk:2024mzs}
\begin{gather} \label{eqn:classical_soln}
    I = -S_0 \chi + \frac{1}{2} \int  d^2 x \sqrt{-g} \Phi(R+2) \\
    ds^2 = - dt^2 + b^2 \cos^2(t) d x^2 , \qq \Phi = p \sin(t) \\
\omega = \delta b \wedge \delta \pb
\end{gather}
The coordinates take values $x \sim x + 1$ and $t\in(-\pi/2,\pi/2)$. The variables $b,p$ are canonical  conjugates. The classical phase space consists of $b > 0$ and $\pb \in \mathbb{R}$. We quantize the system in the $b$ basis to obtain states $\lb b' |b \rb=\delta(b-b')$ with canonical commutation relations $[b,\pb]=i$.\footnote{We mention an additional ambiguity in the quantization procedure. When writing down coordinates on phase space we could have chosen $x=\frac{1}{n}b^n$ with canonical conjugate momentum $p_x$. The states would then be delta function normalized as $\lb x | x' \rb = \frac{1}{b^{n-1}}\delta(b-b')$ in the geodesic length $b$. We will later normalize our states in $\hbu$ to match the conventions we choose in this section.} The wavefunctions $\psi(b)$ will be square integrable and supported on the positive real axis.
\be
|\psi\rb = \int_0^\infty d b \psi(b) |b\rb \qq \lb b | b' \rb = \delta(b-b')
\ee
This system is identical to single-particle quantum mechanics on the half line where the momentum operator $\pb = -i \partial_b$ is not self-adjoint and is not a good quantum observable (see for example \cite{Bonneau:1999zq}).
A better behaved Hermitian operator is instead $\pb^2 =- \partial_b^2$ which has a continuous family of self-adjoint extensions labelled by a choice of boundary conditions at the origin $\psi(0)=\lambda \psi'(0)$ with $\lambda \in \mathbb{R}$. We choose Dirichlet boundary conditions with $\lambda=0$, for which $\pb^2$ is nonnegative. Indeed, we will momentarily see that the most natural observables on classical phase space are functions of $\pb^2$ instead of $\pb$ and so the lack of self-adjointness of $\pb$ will not be an issue.

\subsection{Classical and quantum observables}
The classical observables on phase space are diffeomorphism invariant integrals over spacetime. For example, the total spacetime volume of the universe is
\be \label{eqn:volume_universe}
(\t{total volume of universe}) = \int d^2 x \sqrt{-g} = 2 b\,.
\ee
We can define more interesting observables by using the value of the dilaton as a clock to measure a quantity when the dilaton takes a particular value. For example, we can measure the volume of a Cauchy slice when the dilaton takes the value $\Phi=\phi_0$
\be
L_{\phi_0}=\int d^2x\sqrt{-g}\,\delta(\Phi(x)-\phi_0) \sqrt{-g^{\mu\nu}\partial_\mu\Phi\partial_\nu\Phi} =b\sqrt{1-\frac{\phi_0^2}{\pb^2}}\,\Theta(|\pb|-|\phi_0|)\,.
\ee
An extra term is inserted in the integrated observable to cancel the Jacobian coming from the delta function. The theta function enforces that for $|\phi_0|>|p|$ the desired Cauchy slice does not exist on the geometry, and the length evaluates to zero. As $|\phi_0| \to |p|$ the slice approaches the singularities and the length goes to zero.  

For the quantum observables we have ambiguity of factor ordering. We can take a symmetric ordering and define
\be
\mathcal{O}_{\t{vol}\,\phi=\phi_0}
=\frac{1}{2}\lr{ b \sqrt{1-\frac{\phi_0^2}{\pb^2}} \pi_{|p|\geq |\phi_0|}+ \pi_{|p|\geq |\phi_0|} \sqrt{1-\frac{\phi_0^2}{\pb^2}}  b}\,.
\ee
We define the projector $\pi_{a\geq b}$ to evaluate to unity when $a\geq b$.

\paragraph{Diverging observables at the big bang/crunch.}
It is interesting to consider observables that diverge at the (conical) singularities. While no curvature invariants diverge, the extrinsic curvature of a constant-dilaton slice diverges. We use the normal defined by the dilaton gradient. The extrinsic curvature on a slice with $\phi=\phi_0$ is
\be
n_\mu=\frac{\partial_\mu\Phi}{\sqrt{-(\partial\Phi)^2}},\qquad
K=\nabla_\mu n^\mu
=\operatorname{sgn}(\pb)\tan t
=\frac{\phi_0}{\sqrt{\pb^2-\phi_0^2}}\quad\hbox{on }\Phi=\phi_0\,.
\ee
Integrating $K^n$ over the slice gives
\be \label{eqn:Kn_classical_observable}
(\t{$K^n$ when $\phi=\phi_0$})=\int d^2x\sqrt{-g}\,\delta(\Phi-\phi_0)\sqrt{-(\nabla\Phi)^2}\,K^n =\frac{b\phi_0^n}{\sqrt{\pb^2}(\pb^2-\phi_0^2)^{(n-1)/2}} \Theta(|\pb|-|\phi_0|)\,.
\ee
For $n>1$ it diverges as the clock value approaches the singularity $|\phi_0|\to|\pb|$. One hope would be that quantum mechanically these singularities are smeared out, as occurs for the bulk-point singularity in AdS/CFT \cite{Maldacena:2015iua}. To define the quantum operator we again take the symmetric ordering
\be \label{eqn:singularityO_quantum}
\mathcal{O}_{K^n, \phi=\phi_0} = \frac{b}{2}  \frac{\phi_0^n}{\sqrt{\pb^2}(\pb^2-\phi_0^2)^{(n-1)/2}} \pi_{|\pb|\geq|\phi_0|} + \pi_{|\pb|\geq|\phi_0|} \frac{\phi_0^n}{\sqrt{\pb^2}(\pb^2-\phi_0^2)^{(n-1)/2}} \frac{b}{2}\,.
\ee

\section{Mapping gravitational states into \texorpdfstring{$\alpha$-states}{alpha-states}}
\label{sec:alpha}

We now briefly review the Saad--Shenker--Stanford (SSS) duality between the Euclidean JT gravitational path integral and a Hermitian matrix integral \cite{Saad:2019lba}, and the $\a$-state interpretation of the latter \cite{Marolf:2020xie}. We denote by $J_i$ any allowed boundary condition for the JT gravity path integral (see \cite{Saad:2019lba,Goel:2020yxl} for a detailed discussion). The duality is
\begin{align}\label{eqn:normalized_jt_matrix}
\zeta(J_1\sqcup\cdots\sqcup J_n)
&=\int_{\{J_1,\ldots,J_n\}}\mathcal Dg\,\mathcal D\Phi\,e^{-I_\jt[g,\Phi]} =\int dH\,e^{-V_{\t{SSS}}(H)}  Z_H(J_1)\cdots Z_H(J_n)\nn\\
&=[\t{HH}|Z(J_1)\cdots Z(J_n)|\t{HH}]=\aleph \int dH_\alpha\,p_\alpha Z_\alpha(J_1)\cdots Z_\alpha(J_n)\,.
\end{align}
The first line is the standard SSS duality \cite{Saad:2019lba} where we integrate over all random Hermitian matrices $H$, with each boundary condition corresponding to a particular functional $Z_{H}(J)$ of the random matrix. The second line is an equivalent re-writing in terms of the Marolf-Maxfield baby universe Hilbert space interpretation. The $\alpha$-states $|H_\alpha]$ are labelled by the spectrum of a fixed instance of the random Hamiltonian $H_\alpha$ and satisfy $[H_\alpha|H_{\alpha'}]=\delta(H_\alpha-H_{\alpha'})$. Here $dH_\alpha$ is the measure on spectra obtained by integrating over the eigenvectors. We have stripped off the sum over disconnected geometries $\aleph=\int dH e^{-V_{\t{SSS}}(H)}$ and defined $p_\alpha=e^{-V_{\t{SSS}}(H_\alpha)}/\aleph$, agreeing with earlier definitions \eqref{eqn:HH_defn} of the Hartle-Hawking state.

From now on, we will normalize the Hartle-Hawking state to have unit norm by taking $|\t{HH}] \to \frac{1}{\sqrt{\aleph}} |\t{HH}]$ so that we have $[\t{HH}| \t{HH}]=1$. This normalization is implemented in the gravitational path integral by not including compact disconnected manifolds.

\subsection{Mapping states}

We now state our proposal for the map $V:\mathcal H_{\mathrm{code}}\subset\mathcal H_{\mathrm{CQG}}\to\hbu$ for a single Lorentzian closed universe. The CQG state is labelled by the geodesic $b$. We take the state in $\hbu$ to be labelled by the same boundary condition.  The operator which adds a geodesic boundary of length $b$ and zero extrinsic curvature to the Hartle-Hawking state is\cite{Goel:2020yxl,Blommaert:2021fob}\footnote{Here and below, we implicitly subtract the disk contribution from $\Tr\cos\lr{b\sqrt{H_\alpha}}$, since a hyperbolic disk cannot have a geodesic boundary.}
\be
Z(b)=\frac{2}{b}\int dH_\alpha\,
\Tr\cos\lr{b\sqrt{H_\alpha}}\,|H_\alpha][H_\alpha|
\ee
We define
\be\label{eqn:V_geodesic}
V|b\rb\equiv |b] =\sqrt{b} Z(b)|\t{HH}] =\frac{2}{\sqrt{b}}\int dH_\alpha \sqrt{p_\alpha} \Tr\cos\lr{b\sqrt{H_\alpha}}\,|H_\alpha]\,,
\ee
where the factor $\sqrt{b}$ is inserted to match our CQG normalization. The gravitational path integral computes the overlaps of these states in a genus expansion given by
\begin{align}\label{eqn:[bb']}
[b|b']
&=\frac{\sqrt{bb'}}{\aleph}\int_{\{b,b'\}}\mathcal Dg\,\mathcal D\Phi\,e^{-I_\jt[g,\Phi]} \equiv \delta(b-b')+F(b,b')\\
&=\delta(b-b')+\sqrt{bb'}\sum_{g=1}^{\infty}e^{-2gS_0}
\left[V_{g,2}(b,b')+
\sum_{\substack{g_1+g_2=g+1\\g_i\geq1}}
V_{g_1,1}(b)V_{g_2,1}(b')\right]
\label{eqn:b|b'}\\
&=\sqrt{bb'}\Bigg[
\raisebox{-0.45\height}{\includegraphics[width=1.2cm,height=0.729cm]{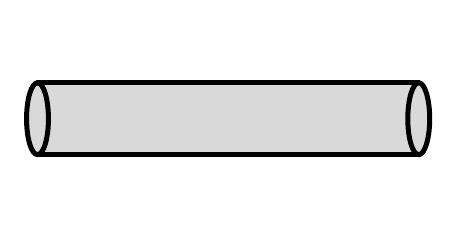}}
+\sum_{g=1}^{\infty}e^{-2gS_0}\Bigg(
\underset{g}{\raisebox{-0.45\height}{\includegraphics[width=1.85cm]{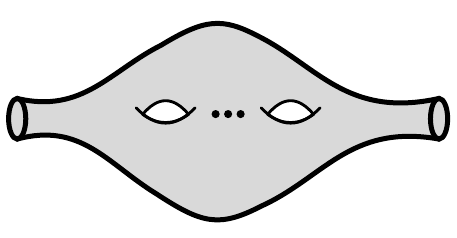}}}
+\sum_{\substack{g_1+g_2=g+1\\g_i\geq1}}
\underset{g_1\qquad g_2}{\raisebox{-0.45\height}{\includegraphics[width=2.9cm]{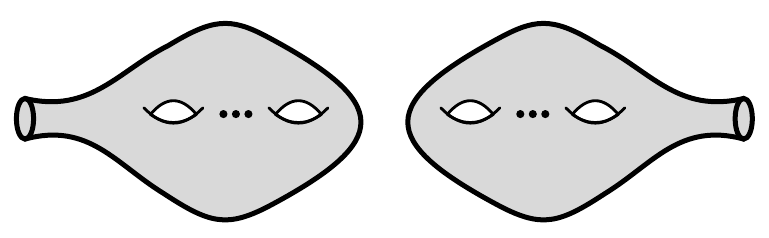}}}
\Bigg)\Bigg].\nonumber
\end{align}
Here $V_{g,n}$ are the Weil--Petersson volumes, discussed in appendix \ref{app:volumes}. For a review on computing amplitudes in JT see \cite{Saad:2019lba,Mertens:2022review}. In the first line we have defined $F(b,b')$ to be the full set of higher genus corrections to the overlap.

The states $|b]$ are complicated linear combinations of $\a$-states. Although states of different lengths are orthogonal in canonical gravity, we see from \eqref{eqn:b|b'} that their images in $\hbu$ have small but nonzero overlaps at large $S_0$ and fixed lengths. This is analogous to the small overlaps between black hole interior states that are orthogonal in the semiclassical description \cite{Penington:2019kki}.

If there were only a finite number of $\a$-states, we could have anticipated that the states $|b]$ could not all be orthogonal. In JT gravity, however, there is a continuum of $\a$-states. The departure from orthogonality in \eqref{eqn:b|b'} is a consequence of the particular map $V$ we have chosen.

How large can the universe be before the higher genus corrections become important? At first sight one might expect that the contribution of each additional handle is suppressed by a factor of $e^{-2S_0}$. However, the Weil--Petersson volumes grow with the lengths of their boundaries. As reviewed in appendix~\ref{app:volumes}, $V_{g,2}(b,b')$ is a polynomial of total degree $6g-2$ in $b$ and $b'$. The disconnected contributions $V_{g_1,1}(b)V_{g_2,1}(b')$ in \eqref{eqn:b|b'} have the same degree, since $V_{g_i,1}$ has degree $6g_i-4$ and $g_1+g_2=g+1$. 

Suppose we restrict both $b$ and $b'$ to be smaller than some $\bmax\gg 1$. Let $F_g(b,b')$ denote the term proportional to $e^{-2gS_0}$ in \eqref{eqn:b|b'}. Then, order by order in the genus expansion,
\be\label{eq:kernel}
\begin{aligned}
{}[b|b']-\delta(b-b') &= F(b,b')=\sum_{g=1}^\infty F_g(b,b')\,,\\
|F_g(b,b')| &\leq C_g e^{-2gS_0}\bmax^{6g-1}\,.
\end{aligned}
\ee 
Here $C_g$ is independent of $\bmax$ and $S_0$, and the extra power of $\bmax$ comes from the factor of $\sqrt{bb'}$ in \eqref{eqn:b|b'}. Thus each additional handle can give a factor of $\bmax^6$, partially compensating for the suppression by $e^{-2S_0}$.

This suggests that we can allow the universe to be exponentially large in $S_0$, provided $\bmax^6 e^{-2S_0}\ll 1$. Throughout the rest of the paper (unless otherwise stated), we take
\be\label{eq:bmax}
\bmax=e^{(1/3-\epsilon)S_0}\,,\qquad 0<\epsilon<1/3\,,
\ee
with $\epsilon$ held fixed as $S_0$ increases. With this choice, $\bmax^6 e^{-2S_0}=e^{-6\epsilon S_0}$. We could allow an order-one factor in the definition \eqref{eq:bmax} of $\bmax$. Doing so would only change the numerical coefficients in our estimates at each order in the genus expansion.

We take $\mathcal H_{\mathrm{code}}$ to be the subspace of CQG states whose wavefunctions vanish for $b>\bmax$. Their images in $\hbu$ are
\be\label{eq:subspace}
| \psi] = \int_0^\bmax d b \psi(b) |b]\,.
\ee
We must still check that the corrections remain small after integrating over the lengths of the universe. Consider any two states $|\phi]$ and $|\psi]$ defined as in \eqref{eq:subspace} by wavefunctions $\phi(b)$ and $\psi(b)$ normalized in canonical gravity. Their inner product in the baby-universe Hilbert space is
\begin{align}\label{eq:packets}
{}[\phi | \psi] &= \underbrace{\int_0^\bmax d b \ol{\phi(b)}\psi(b)}_{\t{CQG inner product}} + \underbrace{\int_0^\bmax d b d b' \ol{\phi(b)} \psi(b') F(b,b')}_{\t{QG correction}}\,, \\*
&=\int_0^\bmax db\,db'\,\ol{\phi(b)}\psi(b')
\q \raisebox{-0.3\height}{\includegraphics[width=2.6cm]{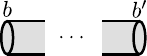}}\,,
\end{align}
The half-cylinders specify the boundary collars. The dots denote the sum over connected and disconnected fillings in a single gravitational path integral.

How large can the second term in \eqref{eq:packets} be? Cauchy--Schwarz gives $\int_0^\bmax db\,|\psi(b)|\leq\sqrt{\bmax}$, and similarly for $\phi$. Thus the two integrations can give at most one additional power of $\bmax$. Using \eqref{eq:kernel}, we find
\be\label{eq:ipbound}
\left|\int_0^\bmax db\,db'\,\ol{\phi(b)}\psi(b')F_g(b,b')\right|
\leq C_g e^{-2gS_0}\bmax^{6g}=C_g e^{-6g\epsilon S_0}\,.
\ee
We see that, order by order in the genus expansion, the corrections to the canonical inner product are suppressed by successive powers of $e^{-6\epsilon S_0}$. The bound is independent of the choice of normalized states in this subspace, so both wavefunctions may depend on $S_0$.

In particular, taking $\phi=\psi$, we see that the normalization of a state also receives exponentially small corrections. We will take these into account when comparing expectation values in the two theories.

\paragraph{Raising the cutoff.}
How much larger could we take $\bmax$ than in \eqref{eq:bmax}? When $\bmax\sim e^{S_0/3}$, the estimate \eqref{eq:ipbound} no longer gives any exponential suppression.

To see whether the correction can be this large, consider the state with $\psi(b)=1/\sqrt{\bmax}$ up to $\bmax$. At $g=1$ the terms of highest degree in \eqref{eqn:b|b'} all have the same sign, so the first correction to $[\psi|\psi]$ is
\be\label{eq:wide}
\frac{1}{\bmax}\int_0^\bmax db\,db'\,F_1(b,b')\sim e^{-2S_0}\bmax^6\,.
\ee
Thus, if we enlarge $\mathcal H_{\mathrm{code}}$ by taking $\bmax\sim e^{S_0/3}$, even the first correction to the inner product need not remain exponentially small for all normalized states in this subspace.

For some states the exponential suppression at each fixed order persists to considerably larger lengths. For each value of $\bmax$, consider a wavepacket $\psi(b)$ supported in an interval of width $O(1)$ just below $\bmax$. The integrations in \eqref{eq:packets} supply no additional power of $\bmax$. By \eqref{eq:kernel}, the correction at each fixed $g$ is then at most of order $\bmax^{-1}(\bmax^6 e^{-2S_0})^g$. However, the expansion parameter $\bmax^6 e^{-2S_0}$ is no longer small when $\bmax\sim e^{S_0/3}$ and the series needs to be resummed to determine if the corrections are large or not. It turns out that we can resum the leading terms in $V_{g,2}$ at large lengths as in \eqref{eqn:B.5}, with a resulting correction to $[\psi|\psi]$ that generically becomes non-negligible at $\bmax\sim S_0^{2/3}e^{S_0/3}$.

How should we interpret the restriction \eqref{eq:bmax} on the size of the universe?\footnote{One might be able to allow much larger universes in other theories. For example, in orientable JT supergravity with even and odd spin structures weighted equally, the boundary Hamiltonian has a nonnegative spectrum and there are no higher genus corrections to the disk or cylinder amplitudes with Neveu--Schwarz boundaries \cite{Stanford:2019vob}. Any corrections to these amplitudes are therefore nonperturbative in $e^{-S_0}$, and one might be able to take $\bmax$ as large as $e^{S_0}$ in this theory.} We see at least two possibilities, and we will not try to decide between them here.
\begin{itemize}
    \item The dynamics of sufficiently large universes may no longer be semiclassical.\footnote{A similar question arises for the interiors of two-sided black holes in JT gravity. The conjectured relation between volume and complexity suggests that the semiclassical growth of the interior length should cease when the length becomes of order $e^{S_0}$ \cite{Iliesiu:2021ari}. It is interesting that the scale $e^{S_0/3}$ that we encounter for closed universes is parametrically smaller.}
    \item Semiclassical dynamics may still apply, but to reproduce it we may have to modify the map $V$ for large $b$. For example, we might try to orthogonalize the states $|b]$.\footnote{One can ask why we did not choose $V$ to be exactly isometric, so that $\lb b|V^\dag V|b'\rb=\delta(b-b')$. We could accomplish this by defining the Gram matrix $G=V^\dag V$ with matrix elements $G_{b' b}=\lb b' | V^\dag V | b \rb$. Orthogonalizing the single-universe states using $|b]_\perp = V G^{-1/2}|b\rb$, we obtain ${}_\perp[b'|b]_\perp=\delta(b'-b)$, assuming that $V^\dag V$ has a bounded inverse on $\mathcal H_{\mathrm{code}}$. This would in general mix states of different lengths. What is surprising is that we can reproduce so many aspects of CQG using the simple geometric map \eqref{eqn:V_geodesic}.}
\end{itemize}

\subsection{Mapping operators}
Given any canonical operator $\mathcal{O}$, it is natural to define the corresponding operator acting on $\hbu$ through $V \mathcal{O} V^\dag$. For products of operators we have multiple options, for example we can choose $V \mathcal{O}_1 \mathcal{O}_2 V^\dag$ or $V \mathcal{O}_1 V^\dag V \mathcal{O}_2 V^\dag$. Since our goal is to find one set of operators that reproduce canonical gravity, we will make the simpler choice and define products through the latter. This gives us the definition of length and momentum squared operators for our subset of states
\begin{gather}
    \hat b = \int_0^\bmax d b b |b] [b| \qq \hat{\pb}^2 = \int_0^\bmax d b |b] \lr{- \partial^2_b [b|}\,.
\end{gather}
These operators are off-diagonal in the $\alpha$ basis.\footnote{For a related observation in two-sided JT gravity, see section~8.4 of \cite{Iliesiu:2024bulk}. There the total geodesic length is the length between the two asymptotic boundaries plus the lengths of any closed components.} Very explicitly from \eqref{eqn:V_geodesic} we have
\be \label{eqn:b_p_operators_hbu}
\hat{b} = \int_0^\bmax d b b \lr{\frac{2}{\sqrt{b}}\int dH_\alpha \sqrt{p_\alpha} \Tr\cos\lr{b\sqrt{H_\alpha}}} \times \lr{\frac{2}{\sqrt{b}}\int dH_{\alpha'} \sqrt{p_{\alpha'}} \Tr\cos\lr{b\sqrt{H_{\alpha'}}}} |H_\alpha] [H_{\alpha'}|\,.
\ee
Similar expressions for arbitrary operators can be obtained by using the exact form of $|b]$ from \eqref{eqn:V_geodesic}. It is this off-diagonal structure that allows us to reproduce the standard canonical commutation relations to leading order in the genus expansion. For example, defining $\hat p$ formally by analogy with \eqref{eqn:b_p_operators_hbu}, we find at cylinder order $[\psi|[\hat b,\hat p]|\chi]=\lb\psi|[b,p]|\chi\rb=i\lb\psi|\chi\rb$.

\paragraph{Self-adjoint extension.}
Since our $\hat{p}^2$ operator is defined on a finite interval, to make it self-adjoint we must specify boundary conditions on the overlap $[b|\psi]$, on which the derivatives act. More concretely, one can check that $[\phi| \hat{p}^2 | \psi] = \ol{[\psi| \hat{p}^2 | \phi]} + \lrb{(\ol{\partial_b[b|\phi]}) [b|\psi] - \ol{[b|\phi]} \partial_b[b|\psi] }_0^\bmax$. One choice of boundary conditions that makes the operator self-adjoint is
\be \label{eqn:self-adjoint-bc}
[b=0|\psi]=0, \q [\bmax| \psi]=0 \q \implies \q \psi(0)=0\,, \q \psi(\bmax) + \int_0^\bmax d b F(\bmax,b)\psi(b) = 0\,.
\ee
Here we used that $F(0,b)=0$ to simplify $[b=0|\psi]=0$ into $\psi(0)=0$. The condition $[\bmax | \psi]=0$ is non-local in $b$ and can be understood intuitively as follows. In standard QM we would demand that $\psi(\bmax)=0$. However, in QG the states $|b], |\bmax]$ are not completely orthogonal. The non-local condition \eqref{eqn:self-adjoint-bc} simply requires the overlap $[\bmax|\psi]$ to vanish, even though $\psi(\bmax)$ need not vanish. In appendix \ref{app:p_spectrum} we study some properties of the spectrum of this operator. We find the eigenvalues are shifted by an exponentially small amount relative to the standard operator on an interval as expected.

\subsection{Expectation values of off-diagonal operators}
\label{sec:off-diagonal-expectationvals}
Expectation values in $\hbu$ are evaluated as in standard quantum mechanics. To evaluate $[\phi|\chi][\chi|\psi]$ gravitationally, one would independently evaluate $[\phi|\chi]$ using the gravitational path integral with boundary conditions $\phi^\dag \sqcup \chi$, and similarly for $[\chi | \psi]$ before taking their product.

The simplest off-diagonal operator is $|H_\alpha][H_{\alpha'}|$ where $H_\alpha$ and $H_{\alpha'}$ have different spectra. This operator doesn't have a genuine gravitational interpretation, but see \cite{Blommaert:2021fob}. A standard example is $[Z(\beta)|H_\alpha][H_{\alpha'}| Z(\beta')] = \sqrt{p_\alpha p_{\alpha'}}\,(\Tr e^{-\beta H_\alpha})(\Tr e^{-\beta' H_{\alpha'}})$ where we defined $| Z(\beta)] = \hat{Z}(\beta)|\t{HH}]$ with $\hat{Z}(\beta)$ the thermal partition function which inserts an asymptotic boundary of length $\beta$.

An example of an off-diagonal operator with a good Euclidean gravitational path integral description is $2 \hat{b}$, the operator for the spacetime volume of the universe given in \eqref{eqn:volume_universe}.
Its expectation value is represented as a product of two distinct gravitational path integrals
\be\label{eqn:b_example}
\begin{aligned}[c]
[\psi|2\hat b|\psi]
&=2\int_0^\bmax db_1\,db_2\,\overline{\psi(b_1)}\psi(b_2)
\int_0^\bmax db\,b\,[b_1|b][b|b_2] \\[1ex]
&=2\int_0^\bmax db_1\,db_2\,\overline{\psi(b_1)}\psi(b_2)
\int_0^\bmax db\,b\,
\quad\raisebox{-0.45\height}{\includegraphics[width=5.7cm]{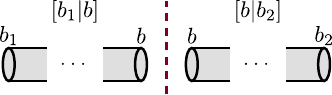}} \\[1ex]
&=2\int_0^\bmax db_1\,db_2\,db\,b\,\overline{\psi(b_1)}\psi(b_2)
\bigl[\delta(b_1-b)+F(b_1,b)\bigr]\bigl[\delta(b-b_2)+F(b,b_2)\bigr]\,.
\end{aligned}
\ee
The dashed red line indicates we do not include any geometries that cross the red line since we are calculating two independent inner products in QM $[b_1|b]$ and $[b|b_2]$, and then correlating them with the integral over $b$. Keeping only the cylinder in each overlap gives $2\int_0^\bmax db\,b|\psi(b)|^2$ which is the standard gravity answer. 

Another example which includes the momentum squared operator is $\hat b\hat p^2$. This doesn't have an obvious interpretation in terms of our relational observables, but it can still be evaluated 
\be\label{eqn:bp2_example}
\begin{gathered}
\begin{aligned}[c]
[\psi|\hat b\hat p^2|\psi]
&=\int_0^\bmax db_1\,db_2\,\overline{\psi(b_1)}\psi(b_2)
\int_0^\bmax db\,db'\,b\,[b_1|b][b|b']
\left(-\partial_{b'}^2[b'|b_2]\right) \\[1ex]
&=\int_0^\bmax db_1\,db_2\,\overline{\psi(b_1)}\psi(b_2)
\int_0^\bmax db\,db'\,b\,
\quad\raisebox{-0.45\height}{\includegraphics[width=6.6cm]{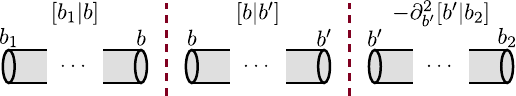}}
\end{aligned}\\[1ex]
\text{\small$\displaystyle\medmuskip=2mu\thinmuskip=2mu
=\int_0^\bmax db_1\,db_2\,db\,db'\,b\,\overline{\psi(b_1)}\psi(b_2)
\bigl[\delta(b_1-b)+F(b_1,b)\bigr]\bigl[\delta(b-b')+F(b,b')\bigr]
(-\partial_{b'}^2)\bigl[\delta(b'-b_2)+F(b',b_2)\bigr]\,.
$}
\end{gathered}
\ee
Here there are three separate gravitational path integrals, and the second derivative acts only on the last overlap. In the last equality we used $[b_1|b_2]=\delta(b_1-b_2)+F(b_1,b_2)$. The delta function contribution is $\int_0^\bmax db\,\overline{\psi(b)}\,b(-\partial_b^2)\psi(b)$ which is the standard gravity answer. 

\paragraph{Agreement with canonical gravity and error bounds.}
How accurately do our operators reproduce canonical gravity? We can bound the error perturbatively using the following argument.

We first consider the Gram matrix $G=V^\dag V$ acting on $\mathcal H_{\mathrm{code}}$, given by $G=\int_0^\bmax db db' |b\rb [b|b'] \lb b'|$ with action $G\psi(b)=\int_0^\bmax d b' \lr{\delta(b-b')+F(b,b')}\psi(b')$. Thus $G=I+F$ on $\mathcal H_{\mathrm{code}}=L^2([0,\bmax])$. We would like to bound the error on a product of operators
\be\label{eq:errgoal}
\Biggl\lvert\underbrace{\frac{[\psi | \hat{O}_1 \cdots \hat{O}_n  | \chi ]}{\sqrt{[\psi | \psi]  [\chi |\chi]}}}_{\t{normalized matrix element in $\hbu$}}  - ~\lb \psi | O_1 \cdots O_n | \chi \rb\Biggr\rvert \leq (\t{bounded error})\,,
\ee
where we take $\psi$ and $\chi$ to be normalized in CQG. Using $\hat O_i=VO_iV^\dagger$, we can write the numerator of the first term as $\lb\psi|GO_1G\cdots O_nG|\chi\rb$. Since $G=I+F$, expanding the $n+1$ factors of $G$ gives $2^{n+1}$ terms, one of which is an amplitude with only cylinders given by the identity $I$. Let us showcase how to bound the error with the operator $b \pb^2$. The above difference of operators, ignoring the state normalization for now, is given by
\be
G b G \pb^2 G - b p^2 = F b G \pb^2 G + b F \pb^2 G + b \pb^2 F\,.
\ee
We have simply classified every contribution according to where the first non-cylinder geometry appears going from left to right. Here and below we understand such identities in matrix elements, with the operators to the left of the first $F$ acting on the bra. For example, the last term gives $\lb \pb^2 b \psi | F | \chi \rb$. For the middle term we have $\lb \psi | b F \pb^2 G | \chi \rb = \lb b \psi | F | \pb^2 G \chi \rb$. We apply \eqref{eq:ipbound} to $b\psi$ and $\pb^2 G\chi$, taking their CQG norms into account. This gives
\be
|\lb b \psi | F | \pb^2 G \chi \rb| \lesssim e^{-6\epsilon S_0} \sqrt{ \lb b \psi | b \psi \rb \lb \pb^2 G \chi | \pb^2 G \chi \rb}\,.
\ee
We can apply this to each of the three terms appearing in the difference between matrix elements
\be\label{eqn:three_overlap_changes}
\left|\lb\psi| G b G \pb^2 G |\chi\rb-\lb\psi| b \pb^2 |\chi\rb \right| \lesssim e^{-6\epsilon S_0} \Bigl(\underbrace{\| b G p^2 G \chi\|}_{\text{left overlap}}+\underbrace{\|b\psi\|\| p^2 G\chi\|}_{\text{middle overlap}}+\underbrace{\| p^2 b\psi \|}_{\text{right overlap}}\Bigr).
\ee
Here we used $\| \psi \|=\sqrt{\lb \psi | \psi \rb}$. With $n$ insertions this can immediately be extended to
\be \label{eqn:error_estimate}
\begin{aligned}
\left| [\psi| \hat{O}_1 \cdots \hat{O}_n | \chi ] - \lb \psi | O_1 \cdots O_n|\chi\rb\right| \lesssim e^{-6\epsilon S_0}\sum_{j=0}^{n}\left\|O_j^\dagger O_{j-1}^\dag\cdots O_1^\dagger\psi\right\|\left\|O_{j+1}G\cdots O_nG\chi\right\|\,,
\end{aligned}
\ee
where each term in the sum is a product of two CQG state norms. Denoting the norms in the two Hilbert spaces by $\|\psi\|_{\rm CQG}=\sqrt{\lb\psi|\psi\rb}$ and $\|\psi\|_{\rm BU}=\sqrt{[\psi|\psi]}$, we can replace the second norm in each term of \eqref{eqn:error_estimate} using
\be\label{eq:norms}
\left\|O_{j+1}G\cdots O_nG\chi\right\|_{\rm CQG}=\left(1+\mathcal O(e^{-6\epsilon S_0})\right)\left\|\hat O_{j+1}\cdots\hat O_n\chi\right\|_{\rm BU}\,.
\ee
This follows from \eqref{eq:ipbound} since $VO_{j+1}G\cdots O_nG|\chi\rb=\hat O_{j+1}\cdots\hat O_n|\chi]$.

It remains to normalize the states $|\psi]$ and $|\chi]$. By \eqref{eq:ipbound}, $\sqrt{[\psi|\psi][\chi|\chi]}=1+\mathcal O(e^{-6\epsilon S_0})$. Dividing \eqref{eqn:error_estimate} by this factor, we need only restore the original normalization of the CQG matrix element. By Cauchy--Schwarz, $|\lb\psi|O_1\cdots O_n|\chi\rb|\leq\|O_n^\dagger\cdots O_1^\dagger\psi\|_{\rm CQG}$, so the resulting correction is bounded by the $j=n$ term in \eqref{eqn:error_estimate} up to an order-one factor. Using \eqref{eq:norms}, we thus obtain the bound sought in \eqref{eq:errgoal},
\be\label{eq:normerr}
\left|\frac{[\psi|\hat O_1\cdots\hat O_n|\chi]}{\sqrt{[\psi|\psi][\chi|\chi]}}-\lb\psi|O_1\cdots O_n|\chi\rb\right|\lesssim e^{-6\epsilon S_0}\sum_{j=0}^n\left\|O_j^\dagger\cdots O_1^\dagger\psi\right\|_{\rm CQG}\left\|\hat O_{j+1}\cdots\hat O_n\chi\right\|_{\rm BU}\,.
\ee
For a fixed number of insertions, the error is therefore exponentially small if the largest of the $n+1$ products of norms stays bounded as $S_0$ increases. This can hold even for unbounded operators such as $p^2$.\footnote{Some of the norms in \eqref{eq:normerr} can be infinite, in which case the bound gives no information even if the matrix elements themselves are finite.}

\subsection{Extrinsic curvature at singularity operator}
\label{sec:symmetrized-singularity}

We now ask whether the classical divergence of \eqref{eqn:Kn_classical_observable} at the big bang/big crunch singularities for $n>1$ persists in the baby-universe Hilbert space. With the symmetric ordering of \eqref{eqn:singularityO_quantum} we define the baby-universe operator
\be 
\hat{\mathcal{O}}_{K^n, \phi=\phi_0} = \frac{\hat b}{2}  \frac{\phi_0^n}{\sqrt{\hat{\pb}^2}(\hat{\pb}^2-\phi_0^2)^{(n-1)/2}} \pi_{|\hat{\pb}|\geq|\phi_0|} + \pi_{|\hat{\pb}|\geq|\phi_0|} \frac{\phi_0^n}{\sqrt{\hat{\pb}^2}(\hat{\pb}^2-\phi_0^2)^{(n-1)/2}} \frac{\hat{b}}{2}\,.
\ee
In the projector, $|\hat{\pb}|$ denotes the positive square root of $\hat{\pb}^2$. Classically, the singularity occurs when the clock reaches $|\phi_0|=|p|$. Quantum mechanically, the restriction to $b\leq\bmax$ gives $\hat{\pb}^2$ a discrete spectrum.\footnote{The spectrum would be discrete even in CQG with the same cutoff. Higher genus corrections change each eigenvalue by an exponentially small fraction, as discussed in appendix~\ref{app:p_spectrum}.} Therefore a typical clock value misses each eigenvalue $\phi_0^2\neq\lambda_k$. The typical clock value will miss the eigenvalue by a distance of order the difference between adjacent eigenvalues. The eigenvalues are to leading order $\lambda_k = (\pi k/\bmax)^2$ and so for $\phi_0\sim O(1)$ we are near eigenvalues with $k\sim \bmax$ with adjacent eigenvalues $\lambda_{k+1}-\lambda_k \sim 1/\bmax$. We will therefore define the ``typical" clock value to be set by the eigenvalue distance
\be
\min_{\lambda_k \geq \phi_0^2}(\lambda_k-\phi_0^2) \sim \frac{1}{\bmax}\,.
\ee
For a typical clock value, the divergent factor in the singularity operator behaves as
\be
\max_{\lambda_k>\phi_0^2}\frac{1}{\lambda_k-\phi_0^2}=\frac{1}{\min_{\lambda_k>\phi_0^2}(\lambda_k-\phi_0^2)}\sim\bmax\,.
\ee

More quantitatively, take a normalized state $|\chi]=\sum_k c_k|\psi_k]$ in orthonormal eigenmodes $\hat p^2|\psi_k]=\lambda_k|\psi_k]$. See appendix \ref{app:p_spectrum} for a perturbative construction of the modes and eigenvalues in $e^{-S_0}$. The symmetric ordering of \eqref{eqn:singularityO_quantum} gives
\be \label{eqn:singularity_op_expectationval}
[\chi|\hat{\mathcal {O}}_{K^n,\phi=\phi_0}|\chi] =\operatorname{Re}\sum_{\substack{k,l\\ \lambda_k>\phi_0^2}} c_l^*c_k\frac{\phi_0^n}{\sqrt{\lambda_k}(\lambda_k-\phi_0^2)^{(n-1)/2}} [\psi_l|\hat b|\psi_k] .
\ee
The real part implements the symmetrization. For the diagonal terms we have approximately $[\psi_k|\hat b|\psi_k]\simeq\bmax/2$, for off-diagonals we have $[\psi_k|\hat b|\psi_l]\simeq - \frac{8 \bmax k l}{\pi^2 (k^2-l^2)^2}$ when $k+l$ is odd. For example, let $\lambda_k$ be the smallest eigenvalue above $\phi_0^2$. For a typical clock value we then have
\be
\left|[\psi_k|\hat{\mathcal {O}}_{K^n,\phi=\phi_0}|\psi_k]\right| \sim \frac{\bmax}{(\bmax^{-1})^{(n-1)/2}} \sim \bmax^{(n+1)/2} \sim e^{\frac{n+1}{2}(\frac13-\epsilon)S_0}.
\ee
Even for a state spread roughly uniformly over $O(\bmax)$ modes including this one, so that $|c_k|^2\sim 1/\bmax$, this diagonal contribution to \eqref{eqn:singularity_op_expectationval} is of order $\bmax^{(n-1)/2}$, which is exponentially large for $n>1$. The precise expectation value will of course depend on the state and choice of clock value.

At fixed $\bmax$, the expectation value in the state $|\psi_k]$ is finite for typical clock values but diverges as we tune $\phi_0^2$ to approach $\lambda_k$ from below. The lack of a divergence for typical clock values can be interpreted as a ``fuzziness" in the location of the singularity when probed with this operator.

\subsection{Bounded quantizations of singular observables}
\label{sec:bounded}

We emphasize that we do not have a fundamental principle that picks out the correct definition of the quantum operator for a given classical observable. To show this, we give an alternative quantization of the observable \eqref{eqn:Kn_classical_observable} that remains finite at the singularity. This quantization is suggested by the absolute value of the coordinate time at which the dilaton reaches $\phi_0$. Taking $\phi_0>0$ for simplicity, we extend this function continuously to $|\pb|\leq\phi_0$ as follows
\be\label{eq:clock}
t(\pb)=\begin{cases}
\arcsin(\phi_0/|\pb|),&|\pb|>\phi_0,\\
\pi/2,&|\pb|\leq\phi_0.
\end{cases}
\ee
Using $\{b,\pb\}=1$, the Poisson bracket of the clock away from $|\pb|=\phi_0$ is $\{b,t\}=-\frac{\phi_0\operatorname{sgn}(\pb)}{|\pb|\sqrt{\pb^2-\phi_0^2}}\Theta(|\pb|-\phi_0)$. The $n=2$ classical observable \eqref{eqn:Kn_classical_observable} and its quantization give
\begin{align}
(\t{$K^2$ when $\phi=\phi_0$})=\phi_0 b\bigl|\{b,t\}\bigr|\,,\\
\hat{\mathcal{O}}'_{K^2, \phi=\phi_0}=\phi_0\hat b^{1/2}\bigl|[\hat b,\hat t]\bigr|\hat b^{1/2}\,,\label{eq:K2op}
\end{align}
where the prime distinguishes this quantization from the one in section~\ref{sec:symmetrized-singularity}. Here we promoted the bracket to a commutator and defined $\hat t=t(\sqrt{\hat{\pb}^2})$. We define the absolute value of an operator $A$ by $|A|=\sqrt{A^\dag A}$. We can see why this observable \eqref{eq:K2op} is finite quantum mechanically. Between two eigenstates of $\hat{\pb}^2$, the commutator involves differences of finite clock times,
\be
[\psi_n | [\hat b,\hat t] | \psi_m] = \lr{t(\sqrt{\lambda_m})-t(\sqrt{\lambda_n})} [\psi_n | \hat b | \psi_m]\,,
\ee
which is finite. This quantization choice has discretized the derivative so that it can no longer take an infinite value. 

To bound the observable over all states we can use the operator norm $\lVert A\rVert = \sup_{\lVert\psi\rVert=1}\sqrt{ [\psi | A^\dag A|\psi]}$ which gives
\be\label{eq:K2bound}
\begin{aligned}
\lVert\hat{\mathcal{O}}'_{K^2,\phi=\phi_0}\rVert &\leq \phi_0\lVert\hat b\rVert\bigl\lVert[\hat b,\hat t]\bigr\rVert \leq 2\phi_0\lVert\hat b\rVert^2\lVert\hat t\rVert\leq \pi\phi_0\lVert\hat b\rVert^2.
\end{aligned}
\ee
The first inequality uses $\lVert AB\rVert\leq\lVert A\rVert\lVert B\rVert$ and $\bigl\lVert\lvert A\rvert\bigr\rVert=\lVert A\rVert$. The second uses the triangle inequality and $\lVert AB\rVert\leq\lVert A\rVert\lVert B\rVert$. The third uses $\lVert\hat t\rVert\leq\pi/2$ from \eqref{eq:clock}. At cylinder order $\|\hat b\|=\bmax$ and the bound is $\pi\phi_0\bmax^2$, which is exponentially large for fixed $\phi_0$. A similar bounded quantization of \eqref{eqn:Kn_classical_observable} exists for any $n>1$.


\section{Multiple universes}\label{sec:multiple_universes}

We briefly explain how to generalize our construction to multiple disconnected universes. We start with two disconnected universes labelled by states $|b_1, b_2\rb$. Since the universes are indistinguishable their wavefunctions must be symmetric $\psi(b_1,b_2) = \psi(b_2,b_1)$. The space of square integrable symmetric wavefunctions is denoted by $\operatorname{Sym}^2 \mathcal{H}$ with a useful symmetrized basis $|b_1,b_2\rangle_S=(|b_1\rangle\otimes|b_2\rangle+|b_2\rangle\otimes|b_1\rangle)/\sqrt2$ where $_S \lb b_1,b_2 | b'_1, b'_2\rb_S = \delta(b_1-b'_1)\delta(b_2-b'_2)+\delta(b_1-b'_2)\delta(b_2-b'_1)$. In this basis any wavefunction $|\psi\rb=\frac{1}{\sqrt{2}}\int d b_1 d b_2 \psi(b_1,b_2) | b_1,b_2\rb_S$ is automatically symmetric and normalization demands $\lb\psi | \psi \rb= \int d b_1 d b_2 |\psi(b_1,b_2)|^2=1$.\footnote{For $n$ indistinguishable universes the Hilbert space is $\operatorname{Sym}^n\mathcal H$ and is spanned by states $|\vec{b}\rb_S=\frac{1}{\sqrt{n!}}\sum_{\sigma \in S_n} |b_{\sigma_1},b_{\sigma_2},\ldots, b_{\sigma_n}\rb$ with inner product ${}_S\lb \vec{b} | \vec{b}' \rb_S = \sum_{\sigma\in S_n} \prod_{i=1}^n \delta(b_i-b'_{\sigma_i})$. The symmetrized wavefunctions are $|\psi\rb = \frac{1}{\sqrt{n!}} \int d \vec{b} \psi(\vec{b})|\vec{b}\rb_S$ with $\lb \psi |\psi \rb = \int d \vec{b} |\psi(\vec{b})|^2=1$.}

The obvious generalization of our prescription for a single universe is to add $n$ geodesic boundaries to the Hartle-Hawking state, giving
\begin{equation}
|b_1,\ldots,b_n]\equiv \left(\prod_{i=1}^n\sqrt{b_i}\,Z(b_i)\right)|\t{HH}]\,.
\end{equation}
Already for two universes this prescription fails to reproduce CQG due to cylinder self-contractions within the bra or ket. For example, $[b_1,b_2|b_1',b_2']\supset \delta(b_1-b_2)\delta(b_1'-b_2')$. To reproduce the CQG inner product approximately, the minimal procedure is to subtract these cylinder self-contractions. We define
\be
V|b_1,b_2\rb_S = |b_1,b_2]_S \equiv |b_1,b_2] - \delta_{12} |\t{HH}] = \begingroup
\tikzset{boundary diagram/.style={x=1mm,y=1mm,baseline=-0.5ex,line width=0.55pt,line join=round,line cap=round}}
\def\labelledRims#1{%
  \foreach \y/\i in {3.75/1,-3.75/2}{%
    \draw[fill=#1] (0,\y) ellipse [x radius=0.76,y radius=2.5];
    \node[anchor=east,inner sep=0pt] at (-1.9,\y) {$b_{\i}$};
  }%
}
\def\bareRims{\begin{tikzpicture}[boundary diagram]\labelledRims{white}\end{tikzpicture}}
\def\bentCylinder{%
  \begin{tikzpicture}[boundary diagram]
    \path[draw=black,fill=black!15] (0,6.25) -- (1.15,6.25)
      arc[start angle=90,end angle=-90,x radius=5.9375,y radius=6.25]
      -- (0,-6.25) -- (0,-1.25) -- (1.15,-1.25)
      arc[start angle=-90,end angle=90,x radius=1.1875,y radius=1.25]
      -- (0,1.25) -- cycle;
    \labelledRims{black!18}
  \end{tikzpicture}%
}
\bareRims \quad - \quad \underbrace{\bentCylinder}_{\displaystyle \delta_{12}}\;|\mathrm{HH}]
\endgroup%
\,,
\ee
where $\delta_{i j}=\delta(b_i-b_j)$. The generalization to multiple universes is immediate
\begin{gather}
|b_1,b_2,b_3]_S \equiv |b_1,b_2,b_3]-\Big(\delta_{12} |b_3]+\t{permutations}\Big)\\
|b_1,b_2,b_3,b_4]_S \equiv |b_1,b_2,b_3,b_4]-\Big(\delta_{12} |b_3,b_4]_S+\t{permutations}\Big)- \lr{ \delta_{12}\delta_{34} |\t{HH}] + \t{permutations} }
\end{gather}
Since a cylinder self-contraction requires at least two boundaries, we have $|\varnothing]_S=|\t{HH}]$ and $|b]_S=|b]$. The general $n$-universe formula subtracts any number $k$ of cylinder self-contractions
\be
\begin{aligned}
|b_1,\ldots,b_n]_S ={}& |b_1,\ldots,b_n] - \sum_{k=1}^{\lfloor n/2\rfloor} \Bigl( \delta_{12}\cdots\delta_{2k-1,2k} |b_{2k+1},\ldots,b_n]_S + \t{permutations} \Bigr).
\end{aligned}
\ee
For each $k$ we sum over the ways of pairing $2k$ of the $n$ boundaries into cylinders. It is important in this subtraction to use the symmetrized states $|\ldots]_S$ which contain no cylinder self-contractions. For general $n$ we define $V|\vec{b}\rb_S=|\vec{b}]_S$.

As an example, the two universe inner product is given by
\be \label{eqn:2-universe_IP}
\begin{aligned}[t]
_S [b_1,b_2|b'_1,b'_2]_S &= \delta(b_1-b'_1)\delta(b_2-b'_2)+\delta(b_1-b'_2)\delta(b_2-b'_1)+(\t{non-cylinder corrections}) \\[3pt]
&= 
\begingroup
\tikzset{
  pair surface/.style={x=1mm,y=1mm,baseline=-0.50ex,line width=0.49pt,line join=round,line cap=round,inner sep=0pt,outer sep=0pt},
  pair skin/.style={draw=black,fill=black!15},
  pair end/.style={draw=black,fill=black!18}
}
\def\pairRim#1#2{\path[pair end] (#1,#2) ellipse[x radius=.43,y radius=1.36];}
\def\pairHole#1#2#3{%
  \begin{scope}[shift={(#1,#2)},rotate=#3]
    \path[fill=white,draw=black] (-1.28,.03) .. controls (-.48,.90) and (.48,.90) .. (1.28,.03) .. controls (.48,-.58) and (-.48,-.58) .. cycle;
    \draw (-1.64,.36) -- (-1.28,.03) (1.28,.03) -- (1.64,.36);
  \end{scope}%
}
\def\pairTube#1#2#3{%
  \begin{scope}[shift={(0,#1)},rotate=#2]
    \path[pair skin] (0,1.36) -- (#3,1.36) -- (#3,-1.36) -- (0,-1.36) -- cycle;
    \pairRim{0}{0}\pairRim{#3}{0}
  \end{scope}%
}
\def\pairCap#1#2#3{%
  \begin{scope}[shift={(#1,#2)},xscale=#3]
    \path[pair skin] (0,1.36) -- (.86,1.36)
      .. controls (1.48,1.36) and (1.97,1.97) .. (3.21,1.97)
      .. controls (4.89,1.97) and (5.84,1.12) .. (5.84,0)
      .. controls (5.84,-1.12) and (4.89,-1.97) .. (3.21,-1.97)
      .. controls (1.97,-1.97) and (1.48,-1.36) .. (.86,-1.36) -- (0,-1.36) -- cycle;
    \pairRim{0}{0}\pairHole{3.34}{0}{0}
  \end{scope}%
}
\def\pairLeft{%
  \node[anchor=east] at (-1.13,3.5) {$\scriptstyle b_1$};
  \node[anchor=east] at (-1.13,-3.5) {$\scriptstyle b_2$};%
}
\def\pairRight#1#2{%
  \node[anchor=west] at (14.33,#1) {$\scriptstyle b'_1$};
  \node[anchor=west] at (14.33,#2) {$\scriptstyle b'_2$};%
}
\def\pairPanel#1{%
  \begin{tikzpicture}[pair surface]
    \pairLeft
    \ifcase#1
      \pairTube{3.5}{0}{13.2}\pairTube{-3.5}{0}{13.2}
    \or
      \pairTube{-3.5}{27.938}{14.941}
      \draw[line width=3.46mm,white] (2.90,1.96) -- (10.30,-1.96);
      \pairTube{3.5}{-27.938}{14.941}
    \or
      \pairTube{3.5}{0}{13.2}\pairHole{6.6}{3.5}{0}\pairTube{-3.5}{0}{13.2}
    \or
      \path[pair skin] (.23,4.84)
        .. controls (5.27,4.01) and (6.84,2.25) .. (13.2,2.25) -- (13.2,-1.17)
        .. controls (6.86,-1.17) and (5.11,-3.76) .. (.23,-4.84) -- (-.23,-2.16)
        .. controls (2.72,-1.62) and (3.82,-.89) .. (3.82,0)
        .. controls (3.82,.89) and (2.72,1.62) .. (-.23,2.16) -- cycle;
      \path[pair end,rotate around={-9.75:(0,3.5)}] (0,3.5) ellipse[x radius=.43,y radius=1.36];
      \path[pair end,rotate around={9.75:(0,-3.5)}] (0,-3.5) ellipse[x radius=.43,y radius=1.36];
      \path[pair end] (13.2,.54) ellipse[x radius=.53,y radius=1.71];
      \pairCap{13.2}{-4.38}{-1}
    \or
      \pairTube{3.5}{0}{13.2}\pairCap{0}{-3.5}{1}\pairCap{13.2}{-3.5}{-1}
    \fi
    \ifnum#1=3 \pairRight{.54}{-4.38}\else\pairRight{3.5}{-3.5}\fi
  \end{tikzpicture}%
}
\def\pairVacuum#1#2{%
  \begin{tikzpicture}[pair surface]
    \begin{scope}[xscale=#1]
      \ifnum#2=1
        \path[pair skin] (0,4.86) -- (1.04,4.86)
          arc[start angle=90,end angle=-90,x radius=4.68,y radius=4.86]
          -- (0,-4.86) -- (0,-2.14) -- (1.04,-2.14)
          arc[start angle=-90,end angle=90,x radius=1.96,y radius=2.14]
          -- (0,2.14) -- cycle;
        \pairRim{0}{3.5}\pairRim{0}{-3.5}\pairHole{4.12}{0}{90}
        \node at (7.12,0) {$\scriptstyle g$};
      \else
        \pairCap{0}{3.5}{1}\pairCap{0}{-3.5}{1}
        \node at (7.70,3.5) {$\scriptstyle g_1$};
        \node at (7.70,-3.5) {$\scriptstyle g_2$};
      \fi
    \end{scope}
    \ifnum#1=1 \pairLeft\else
      \node[anchor=west] at (1.13,3.5) {$\scriptstyle b'_1$};
      \node[anchor=west] at (1.13,-3.5) {$\scriptstyle b'_2$};
    \fi
  \end{tikzpicture}%
}
\def\pairHH#1{\left(\sum_{g\geq1}\pairVacuum{#1}{1}+\sum_{g_1,g_2\geq1}\pairVacuum{#1}{2}\right)}
\begin{aligned}[t]
&\pairPanel{0}+\pairPanel{1}+\pairPanel{2}+\pairPanel{3}+\pairPanel{4}\\[5pt]
&{}+\cdots+\pairHH{1}\;\pairHH{-1}
\end{aligned}%
\endgroup%

\end{aligned}
\ee
The first two diagrams give the canonical gravity answer. The next three diagrams give examples of exponentially small higher genus corrections. As an example, the third diagram with a handle on the upper cylinder gives $e^{-2S_0}\sqrt{b_1b'_1}V_{1,2}(b_1,b'_1)\delta(b_2-b'_2)$. The second line gives the full set of geometries which are disconnected between bra and ket. Similar expansions apply for the $n$-universe inner products.

One can then see that at cylinder order $_S[b'_1,\ldots,b'_n|b_1,\ldots,b_n]_S$ will sum over contractions of each bra boundary to each ket boundary giving $n!$ possible pairings and reproduce the $\operatorname{Sym}^n\mathcal H$ inner products. The perturbative bound \eqref{eqn:multi_universe_IP_error_final} in appendix~\ref{app:multi_universe_innerproduct_estimate} shows that for fixed $n$, the corrections to the inner product of any two $n$-universe states normalized in CQG are exponentially small. For fixed $n\ne n'$, the inner product of an $n$-universe state and an $n'$-universe state is itself exponentially small as explained around \eqref{eqn:different_number_universes_IP}.

\paragraph{Defining multi-universe operators.}
The valid classical operators are those that preserve the exchange symmetry and hence map the symmetrized Hilbert space back into itself. We will only consider the case of two universes. Simple examples are $2(b_1 + b_2)$ which measures the total volume and $4b_1 b_2$ which measures the product of volumes. For simplicity we only consider observables which are functions of $b$. For any symmetric observable $A(b,b')$ the prescription $VAV^\dag$ gives
\be\label{eqn:2universe_observables}
\widehat A=\frac{1}{2}\int_0^{\bmax} db\int_0^{\bmax} db' A(b,b')|b,b']_S {}_S[b,b'|.
\ee
The $1/2$ is because we integrate over the full range and not $b'<b$. An example of a two universe amplitude is for the product $A=b_1 b_2$
\be
\begin{aligned}[c]
_S[b_1,b_2|\widehat{b_1b_2}|b'_1,b'_2]_S &= \frac12\int_0^{\bmax} db\int_0^{\bmax} db' bb' \bigl(_S[b_1,b_2|b,b']_S\bigr)\bigl(_S[b,b'|b'_1,b'_2]_S\bigr) \\[2pt]
&= \frac12\int_0^{\bmax} db\int_0^{\bmax} db'\; b b' \quad \raisebox{-0.42\height}{\includegraphics[width=6.4cm]{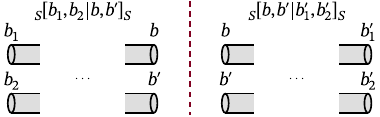}} \\[2pt]
&= b_1b_2\,{}_S\langle b_1,b_2|b'_1,b'_2\rangle_S+(\t{non-cylinder corrections}),
\end{aligned}
\ee
where we again do not sum over geometries that connect different inner products.

For general symmetric two-universe wavefunctions $\psi_2$ and $\phi_2$ normalized in CQG, the error in the matrix element is exponentially small compared with the maximum value $\bmax^2$ of $b_1b_2$,
\be
\left|[\psi_2|\widehat{b_1b_2}|\phi_2]-\lb\psi_2|b_1b_2|\phi_2\rb\right|
\lesssim \bmax^2 e^{-6\epsilon S_0}\,.
\ee
This follows by applying the perturbative argument of section~\ref{sec:off-diagonal-expectationvals} to the two inner products above, using the bound \eqref{eqn:multi_universe_IP_error_final} in appendix~\ref{app:multi_universe_innerproduct_estimate} and $bb'\leq\bmax^2$.

\section{Discussion}
In this work we have shown how gravity in a closed universe can emerge in the Marolf-Maxfield Hilbert space of closed universes $\hbu$ \cite{Marolf:2020xie} using operators that mix $\alpha$-sectors. Our construction works for a large subspace of states, and the agreement with canonical gravity becomes exact as $S_0 \to \infty$ under the conditions described in section~\ref{sec:off-diagonal-expectationvals}. Our goal has been to construct a set of operators that reproduce canonical gravity, and we emphasize that our choice of operators is not unique and can be modified by terms that are exponentially small in $S_0$.

From the perspective of a CFT living on an asymptotic AdS boundary, these operators mix super-selection sectors and exist beyond the standard operators present in AdS/CFT. We end with some comments.

\begin{itemize}
    \item $\alpha$-states can only be determined once the theory $\zeta(J)$ is specified. Currently, multiple $\alpha$-states have been found in 2d QG theories \cite{DiFrancesco:1993cyw,Ginsparg:1993is,Saad:2019lba,Stanford:2019vob,Marolf:2020xie,Marolf:2024jze,Zhao:2026mpl,Bintanja:2026vkr}. It would be interesting to understand $\alpha$-states in a 2d model of dS, see \cite{MTY,Cotler:2019nbi,Collier:2024kmo,Collier:2025pbm}.
    
    \item Our construction breaks down if the theory has only a single $\alpha$-sector. In this case $\hbu$ is spanned by $|\alpha]$, so all our operators are proportional to the identity, $\hat{\mathcal{O}} \propto |\alpha][\alpha|$.\footnote{It's useful to contrast the breakdown of our results in a single $|\alpha]$ sector with observer rules proposed in
    \cite{Harlow:2025pvj,Abdalla:2025gzn}. The observer rules defined a different Hilbert space which the operators acted on while we work with the baby-universe Hilbert space. See \cite{Chen:2025fwp,Nomura:2025whc,Harlow:2026hky,Zhao:2026mpl,Abdalla:2026mxn,Freivogel:2026tka,Jafferis:2026mgr} for some further related discussion.}

    \item What does all of this mean for higher dimensional QG? In higher dimensions, a natural set of super-selection sectors for the boundary algebra would be specified by boundary conditions at infinity, for example by the five-form flux $N$ in the gravity dual of 4d $SU(N)$ SYM. Such sectors could reasonably be labelled $\alpha$-sectors. Kudler-Flam and Witten \cite{Kudler-Flam:2025cki,Kudler-Flam:2026nzz} suggested that one may be able to define a bulk gravity theory $\zeta$ in $AdS_5 \times S^5$ by averaging over $N$ in $SU(N)$ SYM using a suitable analytic continuation. Our construction then suggests identifying the $\alpha$-states with $|N]$ and considering off-diagonal operators $|N][N'|$. We emphasize these are not CFT operators. Relatedly, if one defined a 2d QG theory by averaging over SYK couplings $J$, the states and operators we have discussed would be linear combinations of $|J]$ and $|J][J'|$ respectively, see \cite{Bettaque:2026fzu} for recent discussion.

    \item Our map $V: \mathcal{H}_{\t{code}}\subset\mathcal{H}_{\t{CQG}} \to \hbu$ reproduces canonical gravity in many states, but does not by itself determine whether the big bang/crunch singularities are resolved. This is despite the fact that $\alpha$-states are non-perturbatively defined and should provide a UV complete description in this simple model. This hints that we are missing a deeper principle that would identify what the ``correct" operators are that describe physics inside a closed universe.
\end{itemize}

\section*{Acknowledgments}

We would like to thank Daniel Jafferis, Juan Maldacena, Jake McNamara, and Douglas Stanford for discussion and especially Don Marolf for many related discussions. This material is based upon work supported by the U.S. Department of Energy, Office of Science, Office of High Energy Physics, under Award Number DE-SC0011702. MU was supported in part by grant NSF PHY-2309135 to the Kavli Institute for Theoretical Physics (KITP) and by grant NSF PHY-2514611.

\appendix

\section{Weil-Petersson volumes} \label{app:volumes}
In this appendix we record some results on Weil-Petersson (WP) volumes that are used in the main text. We are primarily interested in the re-summation over all geometries with two geodesic boundaries $b_1,b_2$, and understanding for what lengths $b$ the volumes become large and which terms in the volume are responsible for this. We will argue the most important geometries are fully connected and the most important terms in the volume are the ``Airy" terms $(m=0)$.

Weil-Petersson volumes are polynomials in the geodesic lengths that take the general form\cite{Mirzakhani:2006eta}
\be
V_{g,n}(\vec{b}) = \sum_{|a|+m = 3g-3+n} \frac{(2\pi^2)^m \int_{\ol{M_{g,n}}} \psi_1^{a_1} \cdots \psi_n^{a_n}\kappa_1^m}{2^{|a|} m! \prod_{i=1}^n a_i!} b_1^{2 a_1} \cdots b_n^{2 a_n}
\ee
where we sum over all n-tuples $\vec{a}=(a_1,\ldots,a_n)$ of non-negative integers and over arbitrary non-negative integers $m$. The integrals are known as intersection numbers. The Airy volumes are given by the $m=0$ term and are of degree $6g-6+2n$ in the lengths $b_i$.

The first two Airy volumes are 
\begin{gather}
V_{g, 1}^{(m=0)}(b)=\frac{b^{6 g-4}}{2^{3 g-2} 24^g(3 g-2)!g!}\\
V^{(m=0)}_{g, 2}(b_1, b_2) = \sum_{a_1+a_2=3g-1} \frac{b_1^{2a_1} b_2^{2a_2}}{2^{3g-1} a_1! a_2! }  \int_{\ol{M_{g, 2}}} \psi_1^{a_1}  \psi_2^{a_2} 
\end{gather}
The intersection numbers/coefficients for the above can be found in \cite{Eynard:2021zcj,Saad:2022kfe,Preskill:2026guv}. We will be interested in the volumes when their all genus re-summation is no longer suppressed in powers of $e^{-S_0}$ and becomes $O(1)$, which was studied in many related contexts \cite{Engelhardt:2020qpv,Antonini:2025nir,Hernandez-Cuenca:2024icn,Hernandez-Cuenca:2024xlg,Preskill:2026guv}. It was previously found that this occurs when $b e^{-S_0/3} \gg 1$ \cite{Preskill:2026guv}, more precisely when $b\sim S_0^{2/3}e^{S_0/3}$. We give an alternative derivation based on the large genus asymptotics of the intersection numbers. We have \cite{liu2011remarkmirzakhanisasymptoticformulae,guo2022largegenusasymptoticspsiclass,Aggarwal_2021,guo2026uniform} 
\be
\lim_{g\to \infty} \frac{24^g g! \prod_{j=1}^n (2 a_j + 1)!!}{(6g+2n-5)!!}\int_{\ol{M_{g, n}}} \psi_1^{a_1} \cdots \psi_n^{a_n} = 1\,,
\ee
where $n$ is held fixed and we have written the result as a limit to avoid specifying the fall-off of the corrections with genus. We believe the corrections will be unimportant since for large lengths the sum over genus will be dominated by terms with very large genus, and the corrections will thus be very small. For the case $m=0$ for $V_{g,2}$ we have $\lb \psi_1^{a_1} \psi_2^{a_2} \rb = \frac{(6g-1)!!}{24^g g! (2a_1 + 1 )!! (2a_2 + 1)!!} (1+O(\frac{1}{g}))$ where we have $a_1+a_2 = 3g-1$ otherwise the integral vanishes. Using this we can re-sum the above
\be \label{eqn:B.5}
\sum_{g=1}^\infty e^{-2g S_0} V_{g,2}^{(m=0)}(b_1, b_2) \approx \sum_{g=1}^\infty e^{-2g S_0} \frac{(b_1+b_2)^{6g}-(b_1-b_2)^{6g}}{2 b_1 b_2 192^g  g! (3g)!} \propto \frac{\exp\lrb{\frac{4}{3} ((\frac{b_1 + b_2}{2})^6e^{-2S_0})^{1/4} }}{b_1 b_2 ((b_1+b_2)^6 e^{-2 S_0})^{1/8}} 
\ee
where the last expression applies for $b_1,b_2\gg e^{S_0/3}$. To estimate when the re-summation becomes large, take $b_1=b_2=b$. For $b=a S_0^{2/3} e^{S_0/3}$ with fixed $a \ll 1$, the re-summed volume is still exponentially suppressed in $S_0$. There is a critical value $a_*=(1/2)^{2/3}$ where the re-summation ceases to be exponentially suppressed. In the main text we defined $F(b_1,b_2)$ with an additional factor of $\sqrt{b_1 b_2}$ relative to the bare WP volumes. This extra factor shifts the critical value to $a_*=(1/4)^{2/3}$.

We can also compute the first correction by setting $m=1$, so that $a_1+a_2=3g-2$. When we are integrating only one $\kappa_1$ factor over moduli space it is equivalent to inserting an additional $\psi^2$ class giving $\int_{\ol{M_{g,2}}} \psi_1^{a_1} \psi_2^{a_2} \kappa_1=\int_{\ol{M_{g,3}}} \psi_1^{a_1} \psi_2^{a_2} \psi_3^2$ \cite{Eynard:2021zcj}. We can then use $\lb \psi_1^{a_1} \psi_2^{a_2} \psi_3^2 \rb = \frac{(6g+1)!!}{15 24^g g! (2a_1 + 1 )!! (2a_2 + 1)!!} (1+O(\frac{1}{g}))$ to obtain
\begin{gather}
\sum_{g=1}^\infty e^{-2g S_0} V_{g,2}^{(m=1)}(b_1, b_2) \approx \sum_{g=1}^\infty \frac{\pi^2(6g+1)!! e^{-2g S_0}}{15 \times 24^g g! (6g-2)! } \frac{(b_1+b_2)^{6g-2}-(b_1-b_2)^{6g-2}}{b_1 b_2} \\
\propto \frac{\big((b_1+b_2)^6 e^{-2 S_0}\big)^{5/8}}{b_1 b_2 (b_1+b_2)^2}\,
\exp\lrb{\frac{4}{3} \Big(\big(\tfrac{b_1 + b_2}{2}\big)^6e^{-2S_0}\Big)^{1/4} }\,.
\end{gather}
For $b=a S_0^{2/3} e^{S_0/3}$ with fixed $a>0$, this term is exponentially suppressed relative to the $m=0$ re-summation. Furthermore, when $a$ is close to $a_*$, the $m=0$ term can become large while the $m=1$ term remains exponentially small. We expect the same exponential suppression for each fixed $m>1$. The genus expansion of the WP volumes is asymptotic, and the double sum over $m$ and $g$ does not converge. Nevertheless, the exponential suppression of the $m=1$ term suggests that the $m=0$ re-summation gives a good approximation in this regime.

When considering two boundary amplitudes we must consider the disconnected geometries as well. It can be straightforwardly found that for $m=0$ we have for $b e^{-S_0/3} \gg 1$
\be \label{eqn:A.8}
\sum_{g=1}^\infty e^{-(2g-1)S_0} V^{(m=0)}_{g,1}(b) \sim b^{-7/4} e^{S_0/4} \exp(\frac{\sqrt{2}}{3} (b e^{-S_0/3})^{3/2})\,.
\ee 
The disconnected contribution at $m=0$ is the product of two such amplitudes, one for each boundary. Since $b_1^{3/2}+b_2^{3/2}<(b_1+b_2)^{3/2}$, this product is exponentially suppressed relative to the fully connected amplitude~\eqref{eqn:B.5} in the regime of interest. We similarly expect the $m=1$ correction to each factor to be exponentially small compared with its $m=0$ contribution.

\section{Multi-universe inner product bounds} \label{app:multi_universe_innerproduct_estimate}
Take two symmetric $n$-universe wavefunctions $\psi_n,\phi_n$ of unit CQG norm supported on $0\leq b_i\leq\bmax$. We will argue our baby universe inner products reproduce CQG up to exponentially small errors if we take $\bmax=e^{(1/3-\epsilon)S_0}$ with $0<\epsilon<1/3$. To be systematic, we group the corrections by the number $m$ of connected components in the sum over geometries
\be \label{eqn:multi_universe_IP_error}
[\psi_n|\phi_n]-\lb\psi_n|\phi_n\rb =\sum_{m=1}^{2n}\sum_{M^{(m)}} [\psi_n|\phi_n]_{M^{(m)}}\,,
\ee
where the sum over $M^{(m)}=\bigsqcup_{a=1}^m M_a$ runs over distinct ways of distributing the $2n$ labelled geodesic boundaries among $m$ connected components. Recall that our states $|\phi_n]$ are defined to subtract self-contracting cylinders.

Each $M_a$ is a connected manifold with a specified set of geodesic boundaries, with the sum over genus on each $M_a$ understood. Completely connected geometries correspond to $m=1$, and completely disconnected geometries to $m=2n$. The contraction over all cylinders, which we have subtracted, belongs to the $m=n$ class.

For a given $M^{(m)}$, let $I_a$ and $J_a$ denote the sets of bra and ket boundary labels belonging to $M_a$, respectively. We have $\bigsqcup_{a=1}^m I_a=\bigsqcup_{a=1}^m J_a=\{1,\ldots,n\}$, $n_a\equiv |I_a|+|J_a|\geq 1$ where $n_a$ is the number of geodesic boundaries of $M_a$. Either $I_a$ or $J_a$ can be empty, since a connected component can end entirely on one side, as in the Hartle--Hawking terms in \eqref{eqn:2-universe_IP}. The contribution of a particular $M^{(m)}$ to the inner product is
\be
[\psi_n|\phi_n]_{M^{(m)}}=\frac{1}{n!}\int_0^\bmax d^n b d^n b'\overline{\psi_n(\vec b)}\phi_n(\vec b')
\sum_{g_1,\ldots,g_m\geq 0}^{\prime} \lr{\prod_{a=1}^m Z^{\t{conn.}}_{g_a,n_a}(\vec b_{I_a},\vec b'_{J_a})}\,,
\ee
where $\vec b_{I_a}=(b_i)_{i\in I_a}$, $\vec b'_{J_a}=(b'_j)_{j\in J_a}$ and $(g_a,n_a)$ specify the genus and number of boundaries of the connected component $M_a$ which has connected gravitational amplitude $Z^{\t{conn.}}_{g_a,n_a}(\vec b_{I_a},\vec b'_{J_a})$. The prime excludes disks, as well as cylinders joining two boundaries of the bra or two boundaries of the ket. It also excludes the terms in which all components are cylinders joining the bra to the ket, since their sum gives the CQG inner product already subtracted above.

\paragraph{Bounding an arbitrary amplitude.}
To bound each term in \eqref{eqn:multi_universe_IP_error}, consider a contribution $M^{(m)}$ with $m$ connected components of fixed genera $\vec g=(g_1,\ldots,g_m)$. Suppose $r$ of those connected components are cylinders with $g_1=\cdots=g_r=0$. The value $r$ can be from $r=0,\ldots,n-1$. Each cylinder joins a bra boundary to a ket boundary, has $\chi_a=0$, and contributes $Z^{\t{conn.}}_{0,2}(b_i,b'_j)=\delta(b_i-b'_j)$. We have already subtracted the contribution where all components are cylinders, corresponding to $r=n$. After relabeling the boundaries and connected components, we have
\be
\prod_{a=1}^m Z^{\t{conn.}}_{g_a,n_a}(\vec b_{I_a},\vec b'_{J_a})=\prod_{i=1}^r\delta(b_i-b'_i)\prod_{a=r+1}^m Z^{\t{conn.}}_{g_a,n_a}(\vec b_{I_a},\vec b'_{J_a}).
\ee
The delta functions identify $b_i=b'_i$ for $i=1,\ldots,r$. Each non-cylinder component has $\chi_a=2-2g_a-n_a<0$, and the total Euler characteristic is $\chi = \sum_{a=1}^m \chi_a$. For a single component $M_a$ which is not a cylinder, relabel its geodesic boundary lengths $(\vec b_{I_a},\vec b'_{J_a})$ as $\vec{b}=(b_1,\ldots,b_{n_a})$. Then
\be
Z^{\t{conn.}}_{g_a,n_a}(\vec{b})=e^{S_0 \chi_a}\sqrt{b_1\cdots b_{n_a}}V_{g_a,n_a}(\vec{b})\,,
\ee
where the extra factor $\sqrt{b_1\cdots b_{n_a}}$ comes from our normalization of the $|b]$ states. The Weil--Petersson volume is a polynomial of degree $3g_a-3+n_a$ in the squared lengths with nonnegative coefficients. Hence
\be
V_{g_a,n_a}(\vec{b})\leq V_{g_a,n_a}(\bmax,\ldots,\bmax)\lesssim \bmax^{6g_a-6+2n_a}=\bmax^{-3\chi_a-n_a}.
\ee

Using this, we can bound the size of the correction to the inner product for fixed $M^{(m)}$ and $\vec g$. Write $\vec b=(\vec b_c,\widehat{\vec b}), \vec b'=(\vec b_c,\widehat{\vec b}')$ where $\vec b_c=(b_1,\ldots,b_r)$ are the shared cylinder lengths and $\widehat{\vec b},\widehat{\vec b}'$ are the remaining $n-r$ independent lengths on either side. We have the following inequalities
\be
\begin{aligned}
\left|[\psi_n|\phi_n]_{M^{(m)},\vec{g}}\right|
&\leq \frac{1}{n!}\int d^n b d^n b'|\psi_n(\vec b)||\phi_n(\vec b')|\prod_{a=1}^m Z^{\t{conn.}}_{g_a,n_a}(\vec b_{I_a},\vec b'_{J_a})\\
&\lesssim \left(\prod_{a=r+1}^m e^{\chi_a S_0}\bmax^{-3\chi_a-n_a/2}\right)\int d^n b d^n b'|\psi_n(\vec b)||\phi_n(\vec b')|\prod_{i=1}^r\delta(b_i-b'_i)\\
&=e^{\chi S_0}\bmax^{-3\chi-(n-r)}\int d^r b_c\left(\int d^{n-r}\widehat b|\psi_n(\vec b)|\right)\left(\int d^{n-r}\widehat b'|\phi_n(\vec b')|\right)\\
&\leq e^{\chi S_0}\bmax^{-3\chi}\int d^r b_c\left(\int d^{n-r}\widehat b|\psi_n(\vec b)|^2\right)^{1/2}\left(\int d^{n-r}\widehat b'|\phi_n(\vec b')|^2\right)^{1/2}\\
&\leq \left(e^{-S_0}\bmax^3\right)^{-\chi}\,.
\end{aligned}
\ee
In the second line we bounded the WP volumes that were not cylinders. In the third line we integrated out the delta functions and used $\sum_{a=r+1}^m n_a=2(n-r)$. In the fourth line we used Cauchy-Schwarz
\be
\int d^{n-r}\widehat b|\psi_n(\vec b)|
\leq \left(\int d^{n-r}\widehat b\right)^{1/2}\left(\int d^{n-r}\widehat b|\psi_n(\vec b)|^2\right)^{1/2}=\bmax^{(n-r)/2}\left(\int d^{n-r}\widehat b|\psi_n(\vec b)|^2\right)^{1/2}.
\ee
In the fifth line we used Cauchy-Schwarz in the form $\int d b_c \sqrt{A(b_c) B(b_c)} \leq \lr{ \int d b_c A(b_c)}^{1/2} \lr{ \int d b_c B(b_c)}^{1/2}$
\be
\begin{aligned}
&\int d^r b_c\left(\int d^{n-r}\widehat b|\psi_n(\vec b)|^2\right)^{1/2}\left(\int d^{n-r}\widehat b'|\phi_n(\vec b')|^2\right)^{1/2}\\
&\leq \left(\int d^r b_c d^{n-r}\widehat b|\psi_n(\vec b)|^2\right)^{1/2}\left(\int d^r b_c d^{n-r}\widehat b'|\phi_n(\vec b')|^2\right)^{1/2}=1.
\end{aligned}
\ee
Since at least one connected component is not a cylinder, $\chi<0$. Furthermore, since the total number of geodesic boundaries is even, $\chi\leq-2$. Thus we have for a contribution with total Euler characteristic $\chi$
\be
\left|[\psi_n|\phi_n]_{M^{(m)},\vec g}\right|\lesssim e^{3\epsilon\chi S_0}
\ee
with cylinder contributions included.

Each term appearing in \eqref{eqn:multi_universe_IP_error} is of this general form, and for each $\chi$ there exist a finite number of contributions to the path integral. Each of these contributions can be bounded by the above and the deviation of our baby universe inner product from CQG is given by
\begin{align}
\label{eqn:multi_universe_IP_error_final}
[\psi_n|\phi_n]-\lb\psi_n|\phi_n\rb =\sum_{\chi}F_\chi\,,
\qq |F_\chi| \lesssim e^{3\epsilon\chi S_0}\,,  
\end{align} 
where a finite number of contributions will appear at each $\chi(\vec{g})<0$.

\paragraph{Inner products between states with different numbers of universes.}  The same argument applies to states $|\psi_n],|\phi_{n'}]$ with different numbers $n\neq n'$ of universes, both held fixed. There no longer exists a geometry where only cylinders contribute, and we bound the remaining geometries that contribute to the inner product. We use the same notation as earlier. For a contribution with $r\leq\min(n,n')$ cylinders, the remaining components have a total of $n+n'-2r$ boundaries. Applying Cauchy--Schwarz to the integrations over the remaining lengths on the two sides gives
\be \label{eqn:different_number_universes_IP}
\begin{aligned}
\left|[\psi_n|\phi_{n'}]_{M^{(m)},\vec{g}}\right|
&\leq \frac{1}{\sqrt{n! n'!}}\int d^n b d^{n'} b'|\psi_n(\vec b)||\phi_{n'}(\vec b')|\prod_{a=1}^m Z^{\t{conn.}}_{g_a,n_a}(\vec b_{I_a},\vec b'_{J_a})\\
&\lesssim \left(\prod_{a=r+1}^m e^{\chi_a S_0}\bmax^{-3\chi_a-n_a/2}\right)\int d^n b d^{n'} b'|\psi_n(\vec b)||\phi_{n'}(\vec b')|\prod_{i=1}^r\delta(b_i-b'_i)\\
&\leq \left(e^{-S_0}\bmax^3\right)^{-\chi}\,.
\end{aligned}
\ee
Since $n\ne n'$, at least one component is not a cylinder, so $\chi\leq-1$. We therefore obtain a perturbative bound of order $e^{-3\epsilon S_0}$ on the inner product. If $n+n'$ is even, $\chi=2m-2\sum_a g_a-n-n'$ is also even, so $\chi\leq-2$ and the bound improves to $e^{-6\epsilon S_0}$.

\section{Spectrum of the momentum squared operator} \label{app:p_spectrum}
In this section we analyze the spectrum of the momentum squared operator as we have defined it in the main text. When checking self-adjointness on a finite interval, the boundary term generated is $[\phi|b] (\partial_b [b|\psi])-(\partial_b[\phi|b]) [b|\psi]\rvert_{0}^\bmax=0$. There are many choices of admissible boundary conditions, we will choose the simplest $[b|\psi]=0$ for $b=0$ and $\bmax$ giving $\psi(0)=0$ and $\psi(\bmax) + \int_0^\bmax db F(\bmax,b) \psi(b)=0$. The non-local condition on the eigenfunctions is solvable.

The eigenvalue equation $\hat{\pb}^2 |\psi_n]=\lambda_n |\psi_n]$ is
\begin{gather}
-\partial_b^2 [b|\psi_n] = \lambda_n\psi_n(b)\\
    -\partial^2_b \lr{ \psi_n(b) + \int_0^\bmax db' F(b',b) \psi_n(b')} = \lambda_n \psi_n(b)
\end{gather}
Since this problem is QM in a finite box, with an exponentially small correction, the eigenfunctions will be perturbations of the standard square well problem. The eigenfunctions need no longer satisfy $\psi_n(\bmax)=0$. We can expand the full overlap in a basis of functions that automatically satisfy the required boundary conditions $[b|\psi_n] = \sum_{k=1}^\infty c_{n k} \psi_k^{(0)}(b)$ with $\psi_k^{(0)}(b)=\sqrt{\frac{2}{\bmax}}\sin(\frac{\pi k b}{\bmax})$. The eigenvalue equation becomes
\be
\lambda_n \psi_n(b)= \sum_{k=1}^\infty c_{n k} \lambda_k^{(0)} \psi_k^{(0)}(b)\, \qq \lambda_k^{(0)} = \lr{\frac{\pi k}{\bmax}}^2\,.
\ee 
The sine series in this equation represents $\psi_n(b)$ in the interior of the interval and need not reproduce its value at $b=\bmax$. We can now plug in this expansion for $\psi_n(b)$ into $[b|\psi_n]=\sum_{k=1}^\infty c_{n k} \psi_k^{(0)}(b)$. Integrating the resulting equation against an eigenfunction $\psi_m^{(0)}$ over the interval we get
\be \label{eqn:eigenvalue_eqn}
\l_n c_{n m} = \l_m^{(0)} c_{n m} + \sum_{k=1}^\infty \int_0^\bmax d b d b' \psi_m^{(0)}(b') F(b',b)  \psi_k^{(0)}(b) \l_k^{(0)} c_{n k}.
\ee
This is an eigenvalue equation for $c_{n m}$. More precisely, it is an eigenvalue equation of the form $(\Lambda^{(0)}+ F \Lambda^{(0)}) \vec{c}_n= \lambda_n \vec{c}_n$ with $\Lambda^{(0)}$ the diagonal matrix of unperturbed eigenvalues. Conjugating this matrix by $\sqrt{\Lambda^{(0)}}$ gives a Hermitian matrix, as expected from the self-adjointness of $\hat p^2$. If one sets the corrections arising from wormholes to zero by setting $F=0$ we get the standard wavefunctions on the interval with solution $c_{n m} = \delta_{n m}$. In what follows we work to first order in $F$. For the eigenvalues we find
\be
\lambda_n = \lr{\frac{n \pi}{\bmax}}^2 \lr{1 + \int_0^\bmax d b d b' \psi_n^{(0)}(b') F(b',b)  \psi_n^{(0)}(b)}
\ee
As a simple example, we can simplify $F$ by considering the simplest wormhole contribution given by $F= e^{-2 S_0}\sqrt{b_1 b_2}V_{g=1,n=2}(b_1,b_2)=e^{-2 S_0}\sqrt{b_1 b_2} \frac{(b_1^2 + b_2^2)^2}{192} + (\t{lower orders})$. This contribution to the eigenvalue correction goes as
\be
\frac{\delta \lambda_n}{\lambda_n^{(0)}} \sim n^{-2} e^{-2 S_0} \bmax^6\,.
\ee
This is exponentially small for our choice of $\bmax$, and decays at increasing mode number $n$. The disconnected contribution at this order has the same $1/n^2$ suppression, since each integration against a sine gives a factor of order $1/n$ by integration by parts.

Similarly, we can solve for the eigenfunctions perturbatively by using $c_{n k}=\delta_{n k}$ in the sum in \eqref{eqn:eigenvalue_eqn} and solving for $c_{n m}$ with $m\neq n$. This gives us
\begin{align}
c_{n m} &=  \frac{\lambda_n^{(0)}}{\lambda_n-\lambda_m^{(0)}} \int_0^\bmax d b d b' \psi_m^{(0)}(b') F(b',b)  \psi_n^{(0)}(b), \qq m \neq n\, \nn\\
&\propto \frac{n^2}{n^2 - m^2}\frac{\bmax^6 e^{-2 S_0}}{n m}\,. 
\end{align}
In the second line we used the same $g=1$ approximation to get an estimate for the magnitude of the correction. As expected, the modes are largely localized on the leading harmonic, and exponentially suppressed on all other harmonics. The eigenfunctions so far are not normalized, but can be normalized by setting $[\psi_n | \psi_n]=1$.

\bibliographystyle{utphys}
\bibliography{references}

\providecommand{\href}[2]{#2}\begingroup\raggedright\begin{thebibliography}{10}

\bibitem{Geheniau:1956invariants}
J.~G{\'e}h{\'e}niau and R.~Debever, ``{Les invariants de courbure de l'espace
  de Riemann {\`a} quatre dimensions},''
  \href{http://dx.doi.org/10.3406/barb.1956.68310}{{\em Bull. Acad. Roy. Belg.
  Cl. Sci.} {\bfseries 42} no.~1, (1956) 114--123}.

\bibitem{Geheniau:1956quatorze}
J.~G{\'e}h{\'e}niau and R.~Debever, ``{Les quatorze invariants de courbure de
  l'espace riemannien {\`a} quatre dimensions},''
  \href{http://dx.doi.org/10.5169/seals-112727}{{\em Helv. Phys. Acta}
  {\bfseries 29} no.~Suppl. IV, (1956) 101--105}.

\bibitem{Komar:1958ymq}
A.~Komar, ``{Construction of a Complete Set of Independent Observables in the
  General Theory of Relativity},''
  \href{http://dx.doi.org/10.1103/PhysRev.111.1182}{{\em Phys. Rev.} {\bfseries
  111} no.~4, (1958) 1182}.

\bibitem{Bergmann:1960wb}
P.~G. Bergmann and A.~B. Komar, ``{Poisson brackets between locally defined
  observables in general relativity},''
  \href{http://dx.doi.org/10.1103/PhysRevLett.4.432}{{\em Phys. Rev. Lett.}
  {\bfseries 4} (1960) 432--433}.

\bibitem{DeWitt:1962cg}
B.~S. DeWitt, ``{The Quantization of geometry},'' in {\em {Gravitation: An
  Introduction to Current Research}}, L.~Witten, ed., ch.~8, pp.~266--381.
\newblock John Wiley \& Sons, New York, 1962.

\bibitem{Marolf:1994wh}
D.~Marolf, ``{Quantum observables and recollapsing dynamics},''
  \href{http://dx.doi.org/10.1088/0264-9381/12/5/011}{{\em Class. Quant. Grav.}
  {\bfseries 12} (1995) 1199--1220},
  \href{http://arxiv.org/abs/gr-qc/9404053}{{\ttfamily arXiv:gr-qc/9404053}}.

\bibitem{Marolf:1994ss}
D.~Marolf, ``{Observables and a Hilbert space for Bianchi IX},''
  \href{http://dx.doi.org/10.1088/0264-9381/12/6/010}{{\em Class. Quant. Grav.}
  {\bfseries 12} (1995) 1441--1454},
  \href{http://arxiv.org/abs/gr-qc/9409049}{{\ttfamily arXiv:gr-qc/9409049}}.

\bibitem{Marolf:1994nz}
D.~Marolf, ``{Almost ideal clocks in quantum cosmology: A Brief derivation of
  time},'' \href{http://dx.doi.org/10.1088/0264-9381/12/10/007}{{\em Class.
  Quant. Grav.} {\bfseries 12} (1995) 2469--2486},
  \href{http://arxiv.org/abs/gr-qc/9412016}{{\ttfamily arXiv:gr-qc/9412016}}.

\bibitem{Brown:1994py}
J.~D. Brown and K.~V. Kucha{\v r}, ``{Dust as a standard of space and time in
  canonical quantum gravity},''
  \href{http://dx.doi.org/10.1103/PhysRevD.51.5600}{{\em Phys. Rev. D}
  {\bfseries 51} (1995) 5600--5629},
  \href{http://arxiv.org/abs/gr-qc/9409001}{{\ttfamily arXiv:gr-qc/9409001}}.

\bibitem{Rovelli:1990ph}
C.~Rovelli, ``{What is observable in classical and quantum gravity?},''
  \href{http://dx.doi.org/10.1088/0264-9381/8/2/011}{{\em Class. Quant. Grav.}
  {\bfseries 8} (1991) 297--316}.

\bibitem{Giddings:2005id}
S.~B. Giddings, D.~Marolf, and J.~B. Hartle, ``{Observables in effective
  gravity},'' \href{http://dx.doi.org/10.1103/PhysRevD.74.064018}{{\em Phys.
  Rev. D} {\bfseries 74} (2006) 064018},
  \href{http://arxiv.org/abs/hep-th/0512200}{{\ttfamily arXiv:hep-th/0512200}}.

\bibitem{Gary:2006mw}
M.~Gary and S.~B. Giddings, ``{Relational observables in 2-D quantum
  gravity},'' \href{http://dx.doi.org/10.1103/PhysRevD.75.104007}{{\em Phys.
  Rev. D} {\bfseries 75} (2007) 104007},
  \href{http://arxiv.org/abs/hep-th/0612191}{{\ttfamily arXiv:hep-th/0612191}}.

\bibitem{Giddings:2007nu}
S.~B. Giddings and D.~Marolf, ``{A Global picture of quantum de Sitter
  space},'' \href{http://dx.doi.org/10.1103/PhysRevD.76.064023}{{\em Phys. Rev.
  D} {\bfseries 76} (2007) 064023},
  \href{http://arxiv.org/abs/0705.1178}{{\ttfamily arXiv:0705.1178 [hep-th]}}.

\bibitem{Marolf:2009wp}
D.~Marolf, ``{Solving the Problem of Time in Mini-superspace: Measurement of
  Dirac Observables},''
  \href{http://dx.doi.org/10.1103/PhysRevD.79.084016}{{\em Phys. Rev. D}
  {\bfseries 79} (2009) 084016},
  \href{http://arxiv.org/abs/0902.1551}{{\ttfamily arXiv:0902.1551 [gr-qc]}}.

\bibitem{Giddings:2006vu}
S.~B. Giddings, ``{Locality in quantum gravity and string theory},''
  \href{http://dx.doi.org/10.1103/PhysRevD.74.106006}{{\em Phys. Rev. D}
  {\bfseries 74} (2006) 106006},
  \href{http://arxiv.org/abs/hep-th/0604072}{{\ttfamily arXiv:hep-th/0604072}}.

\bibitem{Marolf:2020xie}
D.~Marolf and H.~Maxfield, ``{Transcending the ensemble: baby universes,
  spacetime wormholes, and the order and disorder of black hole information},''
  \href{http://arxiv.org/abs/2002.08950}{{\ttfamily arXiv:2002.08950
  [hep-th]}}.

\bibitem{Colafranceschi:2023PathIntegrals}
E.~Colafranceschi, X.~Dong, D.~Marolf, and Z.~Wang, ``{Algebras and Hilbert
  spaces from gravitational path integrals: Understanding Ryu-Takayanagi/HRT as
  entropy without AdS/CFT},'' \href{http://arxiv.org/abs/2310.02189}{{\ttfamily
  arXiv:2310.02189 [hep-th]}}.

\bibitem{Coleman:1988cy}
S.~R. Coleman, ``{Black Holes as Red Herrings: Topological Fluctuations and the
  Loss of Quantum Coherence},''
  \href{http://dx.doi.org/10.1016/0550-3213(88)90110-1}{{\em Nucl. Phys. B}
  {\bfseries 307} (1988) 867--882}.

\bibitem{Giddings:1988cx}
S.~B. Giddings and A.~Strominger, ``{Loss of Incoherence and Determination of
  Coupling Constants in Quantum Gravity},''
  \href{http://dx.doi.org/10.1016/0550-3213(88)90109-5}{{\em Nucl. Phys. B}
  {\bfseries 307} (1988) 854--866}.

\bibitem{Almheiri:2019hni}
A.~Almheiri, R.~Mahajan, J.~Maldacena, and Y.~Zhao, ``{The Page curve of
  Hawking radiation from semiclassical geometry},''
  \href{http://dx.doi.org/10.1007/JHEP03(2020)149}{{\em JHEP} {\bfseries 03}
  (2020) 149},
\href{http://arxiv.org/abs/1908.10996}{{\ttfamily arXiv:1908.10996 [hep-th]}}.

\bibitem{Penington:2019kki}
G.~Penington, S.~H. Shenker, D.~Stanford, and Z.~Yang, ``{Replica wormholes and
  the black hole interior},'' \href{http://arxiv.org/abs/1911.11977}{{\ttfamily
  arXiv:1911.11977 [hep-th]}}.

\bibitem{McNamara:2020uza}
J.~McNamara and C.~Vafa, ``{Baby Universes, Holography, and the Swampland},''
  \href{http://arxiv.org/abs/2004.06738}{{\ttfamily arXiv:2004.06738
  [hep-th]}}.

\bibitem{Usatyuk:2024mzs}
M.~Usatyuk, Z.-Y. Wang, and Y.~Zhao, ``{Closed universes in two dimensional
  gravity},'' \href{http://arxiv.org/abs/2402.00098}{{\ttfamily
  arXiv:2402.00098 [hep-th]}}.

\bibitem{Usatyuk:2024isz}
M.~Usatyuk and Y.~Zhao, ``{Closed universes, factorization, and ensemble
  averaging},'' \href{http://dx.doi.org/10.1007/JHEP02(2025)052}{{\em JHEP}
  {\bfseries 02} (2025) 052}, \href{http://arxiv.org/abs/2403.13047}{{\ttfamily
  arXiv:2403.13047 [hep-th]}}.

\bibitem{Saad:2019lba}
P.~Saad, S.~H. Shenker, and D.~Stanford, ``{JT gravity as a matrix integral},''
\href{http://arxiv.org/abs/1903.11115}{{\ttfamily arXiv:1903.11115 [hep-th]}}.

\bibitem{Navarro-Salas:1992bwd}
J.~Navarro-Salas, M.~Navarro, and V.~Aldaya, ``{Covariant phase space
  quantization of the Jackiw-Teitelboim model of 2-D gravity},''
  \href{http://dx.doi.org/10.1016/0370-2693(92)90602-Z}{{\em Phys. Lett. B}
  {\bfseries 292} (1992) 19--24}.

\bibitem{Bonneau:1999zq}
G.~Bonneau, J.~Faraut, and G.~Valent, ``{Selfadjoint extensions of operators
  and the teaching of quantum mechanics},''
  \href{http://dx.doi.org/10.1119/1.1328351}{{\em Am. J. Phys.} {\bfseries 69}
  (2001) 322}, \href{http://arxiv.org/abs/quant-ph/0103153}{{\ttfamily
  arXiv:quant-ph/0103153}}.

\bibitem{Maldacena:2015iua}
J.~Maldacena, D.~Simmons-Duffin, and A.~Zhiboedov, ``{Looking for a bulk
  point},'' \href{http://dx.doi.org/10.1007/JHEP01(2017)013}{{\em JHEP}
  {\bfseries 01} (2017) 013}, \href{http://arxiv.org/abs/1509.03612}{{\ttfamily
  arXiv:1509.03612 [hep-th]}}.

\bibitem{Goel:2020yxl}
A.~Goel, L.~V. Iliesiu, J.~Kruthoff, and Z.~Yang, ``{Classifying boundary
  conditions in JT gravity: from energy-branes to $\alpha$-branes},''
  \href{http://arxiv.org/abs/2010.12592}{{\ttfamily arXiv:2010.12592
  [hep-th]}}.

\bibitem{Blommaert:2021fob}
A.~Blommaert, L.~V. Iliesiu, and J.~Kruthoff, ``{Gravity factorized},''
  \href{http://arxiv.org/abs/2111.07863}{{\ttfamily arXiv:2111.07863
  [hep-th]}}.

\bibitem{Mertens:2022review}
T.~G. Mertens and G.~J. Turiaci, ``{Solvable models of quantum black holes: a
  review on Jackiw\textendash{}Teitelboim gravity},''
  \href{http://dx.doi.org/10.1007/s41114-023-00046-1}{{\em Living Rev. Rel.}
  {\bfseries 26} no.~1, (2023) 4},
  \href{http://arxiv.org/abs/2210.10846}{{\ttfamily arXiv:2210.10846
  [hep-th]}}.

\bibitem{Stanford:2019vob}
D.~Stanford and E.~Witten, ``{JT Gravity and the Ensembles of Random Matrix
  Theory},'' \href{http://arxiv.org/abs/1907.03363}{{\ttfamily arXiv:1907.03363
  [hep-th]}}.

\bibitem{Iliesiu:2021ari}
L.~V. Iliesiu, M.~Mezei, and G.~S\'arosi, ``{The volume of the black hole
  interior at late times},''
  \href{http://dx.doi.org/10.1007/JHEP07(2022)073}{{\em JHEP} {\bfseries 07}
  (2022) 073}, \href{http://arxiv.org/abs/2107.06286}{{\ttfamily
  arXiv:2107.06286 [hep-th]}}.

\bibitem{Iliesiu:2024bulk}
L.~V. Iliesiu, A.~Levine, H.~W. Lin, H.~Maxfield, and M.~Mezei, ``{On the
  non-perturbative bulk Hilbert space of JT gravity},''
  \href{http://dx.doi.org/10.1007/JHEP10(2024)220}{{\em JHEP} {\bfseries 10}
  (2024) 220}, \href{http://arxiv.org/abs/2403.08696}{{\ttfamily
  arXiv:2403.08696 [hep-th]}}.

\bibitem{DiFrancesco:1993cyw}
P.~Di~Francesco, P.~H. Ginsparg, and J.~Zinn-Justin, ``{2-D Gravity and random
  matrices},'' \href{http://dx.doi.org/10.1016/0370-1573(94)00084-G}{{\em Phys.
  Rept.} {\bfseries 254} (1995) 1--133},
  \href{http://arxiv.org/abs/hep-th/9306153}{{\ttfamily arXiv:hep-th/9306153}}.

\bibitem{Ginsparg:1993is}
P.~H. Ginsparg and G.~W. Moore, ``{Lectures on 2-D gravity and 2-D string
  theory},'' in {\em {Theoretical Advanced Study Institute (TASI 92): From
  Black Holes and Strings to Particles}}, pp.~277--469.
\newblock 10, 1993.
\newblock \href{http://arxiv.org/abs/hep-th/9304011}{{\ttfamily
  arXiv:hep-th/9304011}}.

\bibitem{Marolf:2024jze}
D.~Marolf, ``{On the nature of ensembles from gravitational path integrals},''
  \href{http://dx.doi.org/10.1088/1751-8121/ad9cd4}{{\em J. Phys. A} {\bfseries
  58} no.~3, (2025) 035204}, \href{http://arxiv.org/abs/2407.04625}{{\ttfamily
  arXiv:2407.04625 [hep-th]}}.

\bibitem{Zhao:2026mpl}
Y.~Zhao, ``{``It from Bit'': the Hartle-Hawking state and quantum mechanics for
  de Sitter observers},'' \href{http://dx.doi.org/10.1007/JHEP09(2026)252}{{\em
  JHEP} {\bfseries 09} (2026) 252},
  \href{http://arxiv.org/abs/2602.05939}{{\ttfamily arXiv:2602.05939
  [hep-th]}}.

\bibitem{Bintanja:2026vkr}
S.~Bintanja and E.~Gesteau, ``{The $\alpha$-states of a string worldsheet},''
  \href{http://arxiv.org/abs/2607.15336}{{\ttfamily arXiv:2607.15336
  [hep-th]}}.

\bibitem{MTY}
J.~Maldacena, G.~J. Turiaci, and Z.~Yang, ``{Two dimensional Nearly de Sitter
  gravity},''
\href{http://arxiv.org/abs/1904.01911}{{\ttfamily arXiv:1904.01911 [hep-th]}}.

\bibitem{Cotler:2019nbi}
J.~Cotler, K.~Jensen, and A.~Maloney, ``{Low-dimensional de Sitter quantum
  gravity},''
\href{http://arxiv.org/abs/1905.03780}{{\ttfamily arXiv:1905.03780 [hep-th]}}.

\bibitem{Collier:2024kmo}
S.~Collier, L.~Eberhardt, B.~M{\"u}hlmann, and V.~A. Rodriguez, ``{Complex
  Liouville String},'' \href{http://dx.doi.org/10.1103/k74n-s63l}{{\em Phys.
  Rev. Lett.} {\bfseries 134} no.~25, (2025) 251602},
  \href{http://arxiv.org/abs/2409.17246}{{\ttfamily arXiv:2409.17246
  [hep-th]}}.

\bibitem{Collier:2025pbm}
S.~Collier, L.~Eberhardt, and B.~M{\"u}hlmann, ``{The complex Liouville string:
  The gravitational path integral},''
  \href{http://dx.doi.org/10.21468/SciPostPhys.19.4.115}{{\em SciPost Phys.}
  {\bfseries 19} no.~4, (2025) 115},
  \href{http://arxiv.org/abs/2501.10265}{{\ttfamily arXiv:2501.10265
  [hep-th]}}.

\bibitem{Harlow:2025pvj}
D.~Harlow, M.~Usatyuk, and Y.~Zhao, ``{Quantum mechanics and observers for
  gravity in a closed universe},''
  \href{http://dx.doi.org/10.1007/JHEP02(2026)108}{{\em JHEP} {\bfseries 02}
  (2026) 108}, \href{http://arxiv.org/abs/2501.02359}{{\ttfamily
  arXiv:2501.02359 [hep-th]}}.

\bibitem{Abdalla:2025gzn}
A.~I. Abdalla, S.~Antonini, L.~V. Iliesiu, and A.~Levine, ``{The gravitational
  path integral from an observer{\textquoteright}s point of view},''
  \href{http://dx.doi.org/10.1007/JHEP05(2025)059}{{\em JHEP} {\bfseries 05}
  (2025) 059}, \href{http://arxiv.org/abs/2501.02632}{{\ttfamily
  arXiv:2501.02632 [hep-th]}}.

\bibitem{Chen:2025fwp}
H.~Z. Chen, ``{Observers seeing gravitational Hilbert spaces: abstract sources
  for an abstract path integral},''
  \href{http://dx.doi.org/10.1007/JHEP10(2025)139}{{\em JHEP} {\bfseries 10}
  (2025) 139}, \href{http://arxiv.org/abs/2505.15892}{{\ttfamily
  arXiv:2505.15892 [hep-th]}}.

\bibitem{Nomura:2025whc}
Y.~Nomura and T.~Ugajin, ``{Nonperturbative quantum gravity in a closed
  Lorentzian universe},'' \href{http://dx.doi.org/10.1007/JHEP10(2025)166}{{\em
  JHEP} {\bfseries 10} (2025) 166},
  \href{http://arxiv.org/abs/2505.20390}{{\ttfamily arXiv:2505.20390
  [hep-th]}}.

\bibitem{Harlow:2026hky}
D.~Harlow, ``{Observers, $\alpha$-parameters, and the Hartle-Hawking state},''
  \href{http://arxiv.org/abs/2602.03835}{{\ttfamily arXiv:2602.03835
  [hep-th]}}.

\bibitem{Abdalla:2026mxn}
A.~I. Abdalla, S.~Antonini, R.~Bousso, L.~V. Iliesiu, A.~Levine, and
  A.~Shahbazi-Moghaddam, ``{Consistent Evaluation of the No-Boundary
  Proposal},'' \href{http://arxiv.org/abs/2602.02682}{{\ttfamily
  arXiv:2602.02682 [hep-th]}}.

\bibitem{Freivogel:2026tka}
B.~Freivogel, A.~Fumagalli, and M.~Pierratos, ``{A Pretty Good Measurement in
  Quantum Cosmology},'' \href{http://arxiv.org/abs/2612.00161}{{\ttfamily
  arXiv:2612.00161 [hep-th]}}.

\bibitem{Jafferis:2026mgr}
D.~L. Jafferis, L.~Rozenberg, and D.~Sarkar, ``{Measurements in a closed
  universe},'' \href{http://arxiv.org/abs/2612.37835}{{\ttfamily
  arXiv:2612.37835 [hep-th]}}.

\bibitem{Kudler-Flam:2025cki}
J.~Kudler-Flam and E.~Witten, ``{Emergent mixed states for baby universes and
  black holes},'' \href{http://dx.doi.org/10.1007/JHEP05(2026)090}{{\em JHEP}
  {\bfseries 05} (2026) 090}, \href{http://arxiv.org/abs/2510.06376}{{\ttfamily
  arXiv:2510.06376 [hep-th]}}.

\bibitem{Kudler-Flam:2026nzz}
J.~Kudler-Flam and E.~Witten, ``{Wormholes and Averaging over N},''
  \href{http://arxiv.org/abs/2605.15180}{{\ttfamily arXiv:2605.15180
  [hep-th]}}.

\bibitem{Bettaque:2026fzu}
V.~Bettaque, M.~Sasieta, B.~Swingle, and A.~Vilar~L{\'o}pez, ``{An SYK wormhole
  under the microscope},'' \href{http://arxiv.org/abs/2610.20699}{{\ttfamily
  arXiv:2610.20699 [hep-th]}}.

\bibitem{Mirzakhani:2006eta}
M.~Mirzakhani, ``{Weil-Petersson volumes and intersection theory on the moduli
  space of curves},''
\href{http://dx.doi.org/10.1090/S0894-0347-06-00526-1}{{\em J. Am. Math. Soc.}
  {\bfseries 20} no.~01, (2007) 1--24}.

\bibitem{Eynard:2021zcj}
B.~Eynard and D.~Lewa{\'n}ski, ``{A natural basis for intersection numbers},''
  \href{http://dx.doi.org/10.13137/2464-8728/35487}{{\em Rend. Ist. Mat. Univ.
  Trieste} {\bfseries 55} (2023) 6},
  \href{http://arxiv.org/abs/2108.00226}{{\ttfamily arXiv:2108.00226
  [math.AG]}}.

\bibitem{Saad:2022kfe}
P.~Saad, D.~Stanford, Z.~Yang, and S.~Yao, ``{A convergent genus expansion for
  the plateau},'' \href{http://arxiv.org/abs/2210.11565}{{\ttfamily
  arXiv:2210.11565 [hep-th]}}.

\bibitem{Preskill:2026guv}
J.~Preskill, M.~Usatyuk, and S.~Vardhan, ``{Negative energies and the breakdown
  of bulk geometry},'' \href{http://arxiv.org/abs/2603.25782}{{\ttfamily
  arXiv:2603.25782 [hep-th]}}.

\bibitem{Engelhardt:2020qpv}
N.~Engelhardt, S.~Fischetti, and A.~Maloney, ``Free energy from replica
  wormholes,'' \href{http://dx.doi.org/10.1103/PhysRevD.103.046021}{{\em Phys.
  Rev. D} {\bfseries 103} (2021) 046021},
  \href{http://arxiv.org/abs/2007.07444}{{\ttfamily arXiv:2007.07444
  [hep-th]}}.

\bibitem{Antonini:2025nir}
S.~Antonini, L.~V. Iliesiu, P.~Rath, and P.~Tran, ``Black hole {Airy} tail,''
  \href{http://dx.doi.org/10.1103/ft96-b212}{{\em Phys. Rev. Lett.} {\bfseries
  135} (2025) 191501}, \href{http://arxiv.org/abs/2507.10657}{{\ttfamily
  arXiv:2507.10657 [hep-th]}}.

\bibitem{Hernandez-Cuenca:2024icn}
S.~Hern{\'a}ndez-Cuenca, ``Entropy and spectrum of near-extremal black holes:
  semiclassical brane solutions to non-perturbative problems,''
  \href{http://dx.doi.org/10.1007/JHEP05(2025)020}{{\em JHEP} {\bfseries 05}
  (2025) 020}, \href{http://arxiv.org/abs/2407.20321}{{\ttfamily
  arXiv:2407.20321 [hep-th]}}.

\bibitem{Hernandez-Cuenca:2024xlg}
S.~Hern{\'a}ndez-Cuenca, N.~Valdes-Meller, and W.~W.-e. Weng, ``A single
  geometry from an all-genus expansion in quantum gravity,''
  \href{http://arxiv.org/abs/2412.08799}{{\ttfamily arXiv:2412.08799
  [hep-th]}}.

\bibitem{liu2011remarkmirzakhanisasymptoticformulae}
K.~Liu and H.~Xu, ``{A remark on Mirzakhani's asymptotic formulae},''
  \href{http://arxiv.org/abs/1103.5136}{{\ttfamily arXiv:1103.5136 [math.AG]}}.

\bibitem{guo2022largegenusasymptoticspsiclass}
J.~Guo and D.~Yang, ``On the large genus asymptotics of psi-class intersection
  numbers,'' \href{http://arxiv.org/abs/2110.06774}{{\ttfamily arXiv:2110.06774
  [math.AG]}}.

\bibitem{Aggarwal_2021}
A.~Aggarwal, ``Large genus asymptotics for intersection numbers and principal
  strata volumes of quadratic differentials,''
  \href{http://dx.doi.org/10.1007/s00222-021-01059-9}{{\em Inventiones
  mathematicae} {\bfseries 226} no.~3, (July, 2021) 897–1010}.

\bibitem{guo2026uniform}
J.~Guo, D.~Yang, and D.~Zagier, ``{On uniform large genus asymptotics of
  Witten's intersection numbers},''
  \href{http://arxiv.org/abs/2603.15233}{{\ttfamily arXiv:2603.15233
  [math-ph]}}.

\end{thebibliography}\endgroup

\end{document}